\documentclass[a4paper,11pt]{article}
\pdfoutput=1
\usepackage{jheppub}
\usepackage{amsmath,amssymb,amsfonts,amsthm,mathtools}
\usepackage{enumitem,booktabs,microtype}
\usepackage{tikz}
\usetikzlibrary{arrows.meta,calc,decorations.markings,decorations.pathmorphing,decorations.pathreplacing,positioning}
\usepackage{hyperref}
\setlist{itemsep=3pt,topsep=5pt}

\theoremstyle{definition}
\newtheorem{theorem}{Theorem}

\numberwithin{equation}{section}
\allowdisplaybreaks[1]

\newcommand{\LE}{\operatorname{LE}}
\newcommand{\cB}{\mathcal B}
\newcommand{\cS}{\mathcal S}
\newcommand{\dd}{\mathrm d}
\newcommand{\rk}{\operatorname{rank}}
\newcommand{\tr}{\operatorname{tr}}
\newcommand{\1}{\mathbf{1}}
\newcommand{\st}{\operatorname{sort}}
\newcommand{\Col}{\mathcal C}
\newcommand{\tC}{\widetilde{\mathcal C}}
\newcommand{\mt}{r_{\rm mix}}

\newcommand{\SU}{\mathrm{SU}}
\newcommand{\ad}{\operatorname{ad}}
\newcommand{\Tr}{\operatorname{Tr}}
\newcommand{\Span}{\operatorname{span}}
\newcommand{\rcol}{r_{\rm col}}
\providecommand{\ii}{\mathrm{i}}
\providecommand{\dd}{\mathrm{d}}

\definecolor{webred}{rgb}{.66,.10,.12}
\definecolor{webblue}{rgb}{.10,.23,.50}
\definecolor{hardviolet}{rgb}{0,.40,.44}
\tikzset{
  web/.style={x=1pt,y=1pt,line cap=round,line join=round,
     font=\small,inner sep=1.1pt,line width=.55pt},
  rail/.style={line width=.72pt,-{Stealth[length=4.2pt,width=3.8pt]}},
  gluon/.style={line width=.55pt,decorate,decoration={coil,
     amplitude=1.75pt,segment length=3.5pt,aspect=.75}},
  graviton/.style={line width=.52pt,decorate,decoration={snake,
     amplitude=1.25pt,segment length=5.1pt,pre length=.5pt,post length=.5pt}},
  prop/.style={line width=.59pt,postaction={decorate},decoration={markings,
     mark=at position .535 with {\arrow{Stealth[length=4.4pt,width=4.0pt]}}}},
  agree/.style={prop,draw=webred},reverseorder/.style={prop,draw=webblue},
  piecept/.style={circle,fill=black,minimum size=3.35pt,inner sep=0pt,outer sep=0pt},
  markedpt/.style={rectangle,fill=black,minimum size=4.55pt,inner sep=0pt,outer sep=0pt}}
\colorlet{webgray}{black!50}
\tikzset{
  web19/.style={web,font=\normalsize,inner sep=1pt},
  wmMid/.style={postaction={decorate},decoration={markings,
     mark=at position .55 with {\arrow{Stealth[length=5.2pt,width=4.5pt]}}}},
  wmCmp/.style={line width=.72pt,wmMid},
  wmRail/.style={line width=.72pt,-{Stealth[length=4.8pt,width=4.2pt]}},
  wmSide/.style={line width=.72pt,wmMid},
  wmGluon/.style={gluon},
  wmDot/.style={piecept,minimum size=4.2pt},
  wmRoot/.style={piecept,fill=webred,minimum size=5pt},
  wmBase/.style={anchor=base,inner sep=0pt},
  wmPass/.style={-{Stealth[length=4.6pt,width=4pt]},line width=.55pt}}
\newcommand{\webdot}[1]{\node[piecept] at (#1) {};}
\definecolor{dim}{gray}{.38}
\newcommand{\webpair}[5]{%
  \begin{scope}[shift={(0,#1)}]
    \draw[prop] ({-20*(#4)},0) .. controls ({-10*(#4)},14.5) and ({10*(#4)},14.5) .. ({20*(#4)},0);
    \draw[prop] ({-20*(#5)},0) .. controls ({-10*(#5)},-14.5) and ({10*(#5)},-14.5) .. ({20*(#5)},0);
    \webdot{-20,0}\webdot{20,0}
    \node[left=2.2pt] at (-20,0) {$#2$};\node[right=2.2pt] at (20,0) {$#3$};
  \end{scope}}

\definecolor{rbred}{rgb}{.66,.10,.12}
\definecolor{rbblue}{rgb}{.10,.23,.50}
\definecolor{matgreen}{rgb}{.10,.38,.29}
\definecolor{wickgray}{gray}{.42}
\tikzset{
 qdiagram/.style={x=1pt,y=1pt,font=\footnotesize,inner sep=1pt,outer sep=0pt,
                  line width=.55pt,line cap=round,line join=round},
 midwayarrow/.style={postaction={decorate},decoration={markings,
          mark=at position #1 with {\arrow{Stealth[length=4.6pt,width=3.4pt]}}}},
 midwayarrow/.default=.57,
 blackline/.style={draw=black,midwayarrow=#1},blackline/.default=.57,
 cutline/.style={draw=wickgray,dash pattern=on 1.7pt off 1.7pt},
 matline/.style={draw=black,line width=.7pt,postaction={decorate},decoration={markings,
          mark=at position #1 with {\arrow{Straight Barb[length=3.2pt,width=4.4pt]}}}},
 matline/.default=.57,
 wilson/.style={line width=.9pt},
 dotv/.style={circle,fill=black,inner sep=0pt,minimum size=2.65pt},
 sqv/.style={rectangle,fill=black,inner sep=0pt,minimum size=3.5pt},
 ruleline/.style={draw=black!65,line width=.32pt}}
\newcommand{\vdotat}[2]{\node[dotv] (#1) at (#2) {};}
\newcommand{\vat}[3]{\node[#2,outer sep=1.55pt] at (#1) {$#3$};}
\newcommand{\matedge}[2]{\draw[matline] (#1)--(#2);}
\newcommand{\gdot}[2]{\fill[#1] (#2) circle (1.35pt);}
\newcommand{\backgluon}[4]{%
 \draw[gluon,rbred] (#1,#3) .. controls (#1,{#3+1.33*(#4)}) and (#2,{#3+1.33*(#4)}) .. (#2,#3);
 \gdot{rbred}{#1,#3}\gdot{rbred}{#2,#3}}

\title{Magnus Weights and Web Mixing}
\author[a]{Li Guo}
\author[b]{and Sungsoo Kim}
\affiliation[a]{Department of Mathematics and Computer Science,\\
Rutgers University, Newark, NJ 07102, U.S.A.}
\affiliation[b]{Department of Physics and Astronomy, Seoul National University,\\
1 Gwanak-ro, Gwanak-gu, Seoul 08826, Korea}
\emailAdd{liguo@rutgers.edu}
\emailAdd{sooo4017@snu.ac.kr}

\abstract{We prove the weighted column-sum rule conjectured by Gardi, Smillie and White for Wilson-line webs. Our construction uses labeled connected correlator pieces, each assigned one replica level, with its internal attachment order preserved. The mixing matrix of a web is a logarithm. For a connected comparison graph and an acyclic source its entries are, up to sign, Magnus weights. Marking a piece gives a logarithmic derivative, with integral entries that represent causal responses for acyclic sources. The nonzero rows for one mark form an integral basis of the mixing row lattice, including cyclic diagrams. A four-loop web with 24 mixing directions has six independent colors for a fundamental line of $\SU(3)$. On a cycle of fundamental exchanges the color and mixing ranks agree. In gravity we recover a third-order double-pole cancellation and compute a restricted column sum in two ways. Both give the same signed Bernoulli number. Its application to higher-order poles assumes factorization at the two ends of the hard evolution.}

\begin{document}
\maketitle
\flushbottom

\bibliographystyle{utphys-modified}
\renewcommand*{\bibfont}{\footnotesize}
\setcounter{footnote}{0}

\section{Introduction}\label{sec:intro}

In computing the Magnusian, the logarithm of the time-evolution operator, we came across a rather rich algebraic structure underlying the weights of the diagrams~\cite{diagrammar,hopf}. We caught another glimpse of it when we asked how much we could learn about the Magnusian from the time evolution of observables~\cite{causal}. As it turns out, much of this structure is already there in the mixing matrices of Wilson-line webs.

The correlator of several Wilson lines is an exponential, and its exponent is a sum over webs~\cite{gardi,connected}. The diagrams of a web contain the same gluons and differ in the order of their attachments along the lines. Each diagram $P$ keeps its kinematic integral $\mathcal I(P)$, and the web mixing matrix $R$ combines the color factors $\Col(Q)$,
\begin{equation}\label{eq:newweb}
 \mathcal W=\sum_P\mathcal I(P)\tC(P),\qquad
 \tC(P)=\sum_Q R(P,Q)\Col(Q).
\end{equation}
The exponent is a logarithm. So is the Magnusian. How far does the similarity go? On the diagonal of $R$ the answer is known. The diagonal entries and the Magnus weights of directed trees are the same signed sum over linear extensions~\cite[Sec.~5.7]{brand}.

To see what lies off the diagonal, we recall how to draw Magnus diagrams~\cite{diagrammar,hopf}. In the red--blue basis, the arrows of a graph follow the time order and carry one of two colors. We write $\omega(G)$ for the Magnus weight of the graph $G$. In a web we have two diagrams at our disposal. We can take the arrows from one and the colors from the other.

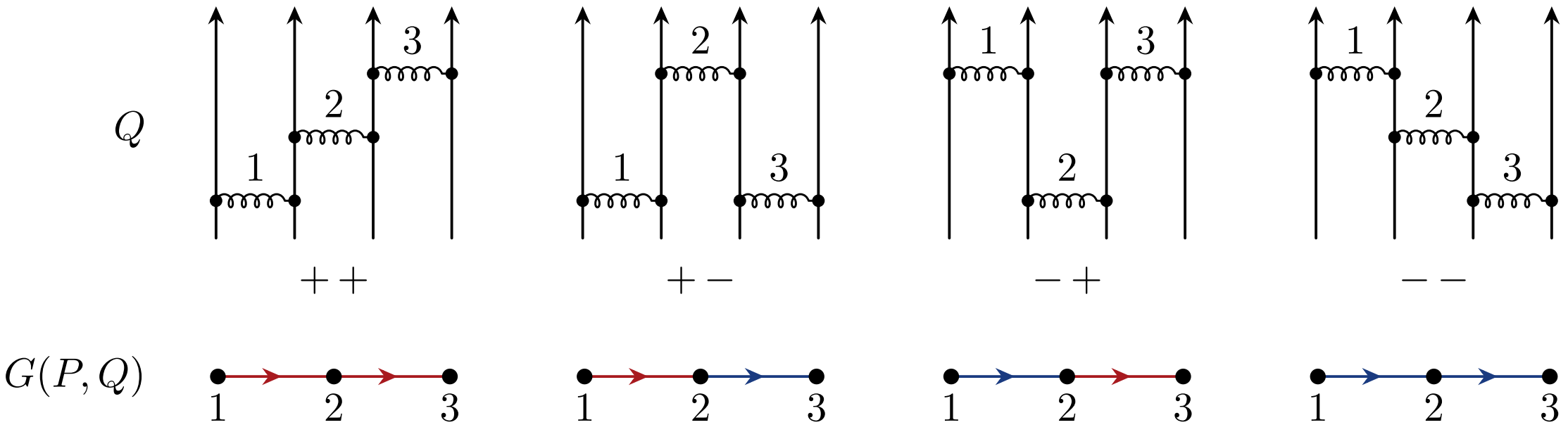
\begin{figure}[!ht]
\centering
\begin{tikzpicture}[web19]
\node[anchor=east] at (-49,29) {$Q$};
\node[anchor=east] at (-49,-37) {$G(P,Q)$};
\foreach \k/\a/\b/\c/\first/\second/\word in {
  0/10/27/44/webred/webred/{{+}\,{+}},
  1/10/44/10/webred/webblue/{{+}\,{-}},
  2/44/10/44/webblue/webred/{{-}\,{+}},
  3/44/27/10/webblue/webblue/{{-}\,{-}}}{
 \begin{scope}[shift={(\k*98,0)}]
  \foreach \x in {-31.5,-10.5,10.5,31.5}
    \draw[wmRail] (\x,0)--(\x,62);
  \foreach \x/\y/\id in {-21/\a/1,0/\b/2,21/\c/3}{
    \draw[wmGluon] (\x-10.5,\y)--(\x+10.5,\y);
    \fill (\x-10.5,\y) circle (1.68pt) (\x+10.5,\y) circle (1.68pt);
    \node[above=4.1pt] at (\x,\y) {$\id$};}
  \node[wmBase] at (0,-14) {$\word$};
  \draw[wmCmp,\first] (-31,-37)--(0,-37);
  \draw[wmCmp,\second] (0,-37)--(31,-37);
  \foreach \x/\id in {-31/1,0/2,31/3}
    \node[wmDot] at (\x,-37) {} node[below=3.5pt] at (\x,-37) {$\id$};
 \end{scope}}
\end{tikzpicture}
\caption{\label{fig:onerow}The arrows follow $P=++$. Each minus sign in $Q$ turns one arrow blue.}
\end{figure}

We call the connected gluon correlators of a web its pieces. Each piece gives a vertex. On each Wilson line in $P$, we draw an arrow from the inner attachment to the outer one for every pair of attachments from distinct pieces. We color the arrow red if $Q$ agrees with $P$ and blue if it disagrees. Let $G(P,Q)$ denote the resulting graph. A time order of $P$ is a total order of its pieces in which every arrow of $P$ points forward. For a connected web of $n$ pieces and a diagram $P$ admitting a time order, we find for every $Q$
\begin{equation}\label{eq:newtable}
 R(P,Q)=(-1)^{n+1}\,\omega\bigl(G(P,Q)\bigr).
\end{equation}
On the diagonal all the arrows are red. As we go along a row, the arrows stay in place and change colors (Fig.~\ref{fig:onerow}).

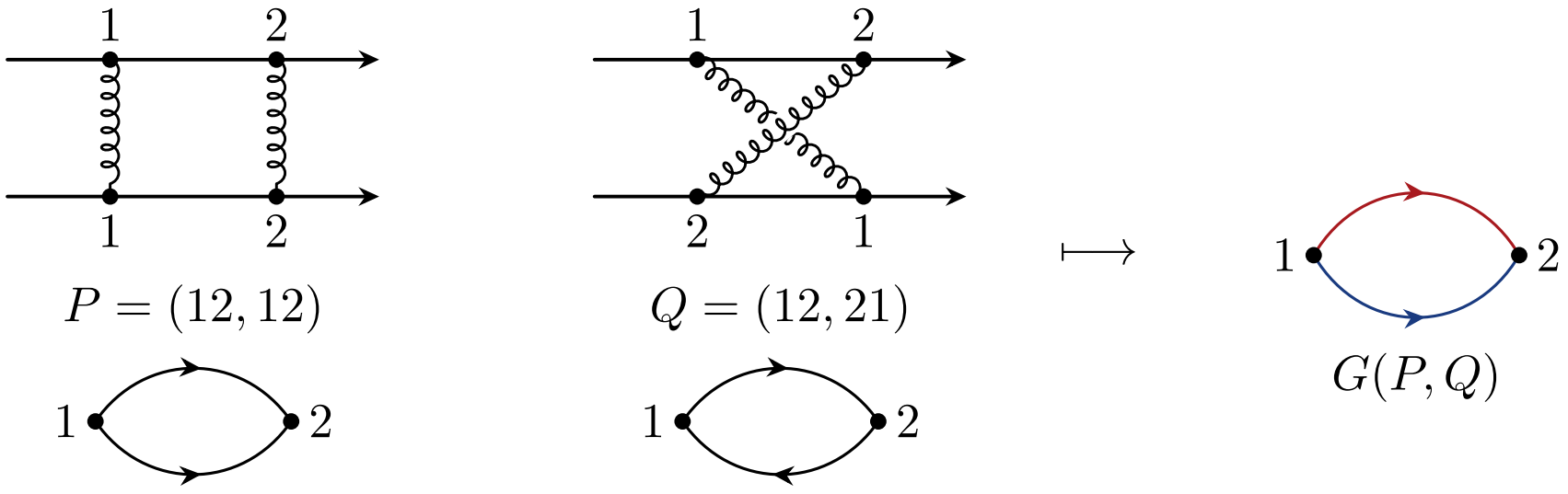
\begin{figure}[!ht]
\centering
\begin{tikzpicture}[web,black]
  \foreach \X/\lft/\rgt in {0/1/2,120/2/1}{
    \begin{scope}[shift={(\X,0)}]
      \foreach \Y in {0,28}{\draw[rail] (-38,\Y)--(38,\Y);}
      \ifnum\X=0
        \draw[gluon] (-17,28)--(-17,0);
        \draw[gluon] (17,28)--(17,0);
      \else
        \draw[gluon] (-17,28)--(17,0);
        \draw[white,line width=5.5pt] (-4,10.7)--(4,17.3);
        \draw[gluon] (17,28)--(-17,0);
      \fi
      \foreach \xx/\topnum/\botnum in {-17/1/\lft,17/2/\rgt}{
        \webdot{\xx,28}\webdot{\xx,0}
        \node[above] at (\xx,30.5) {$\topnum$};
        \node[below] at (\xx,-2.5) {$\botnum$};}
      \ifnum\X=0
        \node at (0,-23) {$P=(12,12)$};
        \webpair{-46}{1}{2}{1}{1}
      \else
        \node at (0,-23) {$Q=(12,21)$};
        \webpair{-46}{1}{2}{1}{-1}
      \fi
    \end{scope}}
  \node at (185,-12) {$\longmapsto$};
  \begin{scope}[shift={(250,-12)}]
    \draw[agree] (-21,0) .. controls (-11,17) and (11,17) .. (21,0);
    \draw[reverseorder] (-21,0) .. controls (-11,-17) and (11,-17) .. (21,0);
    \webdot{-21,0}\webdot{21,0}
    \node[left=2.1pt] at (-21,0) {$1$};\node[right=2.1pt] at (21,0) {$2$};
    \node at (0,-25) {$G(P,Q)$};
  \end{scope}
\end{tikzpicture}
\caption{\label{fig:ladder}In the two ladders each Wilson line gives one comparison.}
\end{figure}

Read the two lines in Fig.~\ref{fig:ladder} from left to right. The ladder $P$ gives $1\to2$ twice. The crossed ladder $Q$ gives $1\to2\to1$. In $G(P,Q)$ the lower arrow still points from $1$ to $2$, now in blue. The crossed ladder has no time order. We can use it as $Q$ in Eq.~\eqref{eq:newtable}, but what if we want it as $P$? The general Magnus formula~\cite{hopf} gives us a whole row in one polynomial, even when the arrows form directed cycles.

Having learned how to compute the individual entries of $R$, we may as well ask what they have in common. Equation~\eqref{eq:newweb} suggests two ways of asking the question. Along a row we sum the color factors, and we would like to know how many independent combinations we need. Down a column we sum the integrals, and we would like to know whether a part of them drops out before we compute any of them.

For the first question we go back to the time evolution of observables. In Ref.~\cite{causal}, we took a logarithmic derivative of the time-evolution operator by inserting an observable at a vertex $v$. The Magnus weight $\omega(G)$ was then replaced by the response $H_\omega(G;v)$. Taking the corresponding logarithmic derivative in a web amounts to marking one of its pieces.

We now look at what the mark does. The replica trick~\cite{replica,gardi} gives each piece a label and sorts the attachments on every line by label, leaving ties in their old order. The pieces with the same label form a block. We read the blocks in order of increasing label. If there are $k$ blocks, the ordered partition contributes $(-1)^{k-1}/k$ to the entry of $R$ taking $P$ to the sorted diagram. For $D_v$ we keep only the partitions with $v$ in the first block. The denominator goes away and we are left with $(-1)^{k-1}$. Thus the entries of $D_v$ are integers.

For the resulting matrix $D_v$ we find, whenever $P$ admits a time order,
\begin{equation}\label{eq:newresponse}
 D_v(P,Q)=H_\omega\bigl(G(P,Q);v\bigr).
\end{equation}
An observable can only see the interactions that lead to it. What is perhaps less obvious is that a single observable sees enough. Mark any one piece and keep the diagrams in which every piece leads to the mark. The corresponding rows of $D_v$ form a $\mathbb Z$-basis of the integer vectors in the rational row space of $R$ (Theorem~\ref{res:root}). This holds with or without directed cycles. In the acyclic case we recover the Dynkin basis~\cite[Prop.~14.16]{topics} (Appendix~\ref{app:dynkin}).

For the second question we are reminded of a conjecture made by Gardi, Smillie and White~\cite{renorm} in their study of the renormalization of webs. Let $s(P)$ count the time orders of the pieces that give $P$. If $P$ has a directed cycle, set $s(P)=0$. They conjectured that
\begin{equation}\label{eq:newcolumn}
 \sum_P s(P)R(P,Q)=0,\qquad n>1.
\end{equation}
In view of Eq.~\eqref{eq:newtable}, we are adding up the Magnus weights of all time orders with $Q$ held fixed. A combinatorial proof is known in special cases~\cite[Sec.~6]{webpos}. Without directed cycles the underlying identity goes back to Athanasiadis and Diaconis~\cite[Prop.~5.11]{walks}, who found it in a study of random walks. We bring it to webs and prove the conjecture for labeled connected pieces, including those with gluon vertices of their own (Theorem~\ref{res:column}). We can thus subtract a common multiple of $s(P)$ from the integrals in Eq.~\eqref{eq:newweb} without knowing anything about the color factors.

We evaluate the color factors in two examples. In a four-loop web with a returning gluon, 24 independent mixing rows give six independent colors on a fundamental line of $\SU(3)$. On a cycle of $m\ge3$ exchanges between fundamental $\SU(N)$ lines, $N\ge2$, all $m+1$ rows of the marked basis give independent colors, including the two that no time order gives.

We also find a use for the column sum in gravity.
At third order in Newton's constant a whole column goes into a double pole of the classical eikonal and the pole cancels~\cite{eikonal}. At fourth order we meet a graviton that is emitted and absorbed. A soft exchange can come before, during or after its flight. What do we get if we keep only the exchanges outside the flight? For any number of commuting soft phases the answer is a Bernoulli number, up to sign. We take the phase from Ref.~\cite{gms} and recover the known fourth-order pole. If the leading pole continues to come only from the two ends of the hard evolution, we predict at sixth order a triple pole proportional to the second frequency moment of the leading radiation spectrum.

We start in Section~\ref{sec:replica} by sorting the attachments with replica labels, and we read a whole row of $R$ from one polynomial. In Section~\ref{sec:column} we go down the columns and prove the conjecture in three ways. In Section~\ref{sec:marked} we come back to the rows. We mark a piece, and we are left with the diagrams in which every piece leads to it. In Section~\ref{sec:examples} we use the rows in two webs and the column in gravity. The marked rows also have a geometry of their own, and we leave it to a separate paper.

\section{Replica sorting and mixing rows}\label{sec:replica}\label{sub:sort}
Once we know how a replica label moves the attachments of a web, we can write down its mixing matrix. In this section we set up the sort and read each row of $R$ from a single Magnus polynomial. We start with the standard bookkeeping for the replica trick. The general master formula then covers every source diagram. For acyclic sources we can also use the special master formula, which turns the rows into sums over descents.

We work over characteristic zero and let matrices act on row vectors from the right. We write $\mt=\rk R$ for the mixing rank. The attachments in Eq.~\eqref{eq:newweb} are ordered from the origin outwards.

Before we can sort a diagram, we have to say what a diagram of the web is and how we compare two of its pieces. Let $V$ be a set of $n\ge1$ labeled connected pieces. A diagram $P$ interleaves their attachments on each Wilson line and keeps the internal order of each piece. Different internal orders give separate sectors. When two distinct pieces have slots on a common line, we compare every such pair of slots and draw an arrow from the inner one to the outer one. We keep repeated comparisons, so we obtain a multigraph, and it may contain directed cycles. We never compare the two ends of a single returning gluon. The comparison skeleton is the simple graph on $V$ that joins two pieces when they meet a common line. It is the same for all diagrams of the web.

\begin{figure}[!ht]
\centering
\begin{tikzpicture}[web19]
\foreach \q/\x in {0/0,1/262}{
  \begin{scope}[shift={(\x,0)}]
    \draw[wmRail] (0,0)--(137,0);
    \draw[wmRail] (0,-43)--(137,-43);
    \ifnum\q=0 \def\first{20}\def\last{109}\else
                 \def\first{60}\def\last{20}\fi
    \begin{scope}[shift={(\first,0)}]
      \draw[wmGluon] (0,0)--(46,-43);
      \fill[white] (23,-21.5) circle (5.45pt);
      \draw[wmGluon] (46,0)--(0,-43);
      \foreach \i/\up/\low in {0/1/2,46/2/1}{
        \fill (\i,0) circle (1.8pt) node[above=2.6pt] {$\up$};
        \fill (\i,-43) circle (1.8pt) node[below=2.6pt] {$\low$};}
    \end{scope}
    \draw[wmGluon,webred,line width=.71pt] (\last,0)--(\last,-43);
    \fill[webred] (\last,0) circle (1.8pt) node[above=2.6pt,webred] {$3$};
    \fill[webred] (\last,-43) circle (1.8pt) node[below=2.6pt,webred] {$3$};
    \node[wmBase] at (68.5,-74)
      {\ifnum\q=0 $P=(123,213)$\else $Q=(312,321)$\fi};
  \end{scope}}
\node at (199.5,-20) {$\xrightarrow{\ \displaystyle f(3)< f(1)= f(2)\ }$};
\end{tikzpicture}
\caption{\label{fig:replicasort}Gluon $3$ moves to the front of both lines. Gluons $1$ and $2$ tie and stay crossed.}
\end{figure}
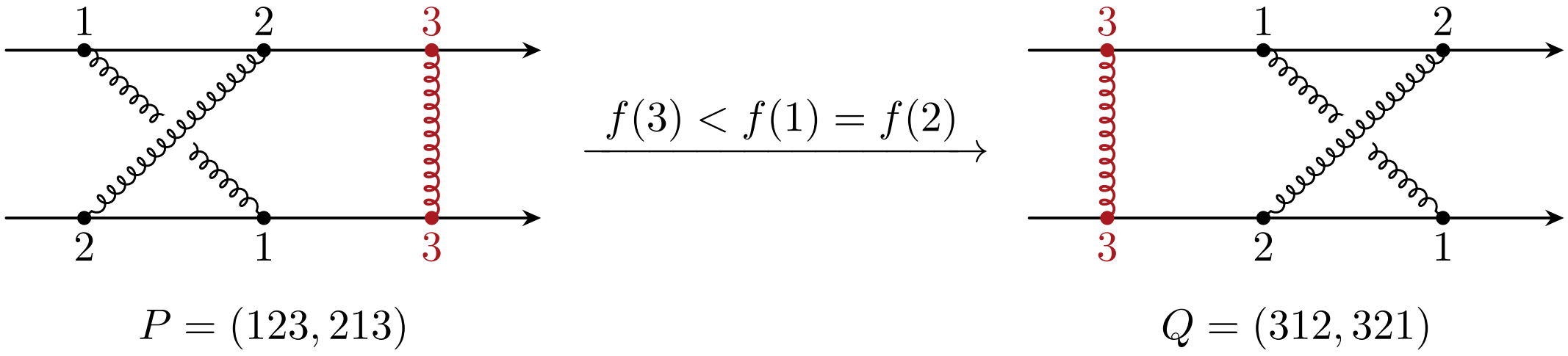

Let $f:V\to[x]$ give each piece a level. We sort every line by increasing level and keep the source order on ties. With $\st_f(P)$ for the sorted diagram, the sorting matrix and the mixing matrix are
\begin{equation}\label{eq:sortdef}
 F_x(P,Q)=\#\{f:\st_f(P)=Q\},\qquad R(P,Q)=[x]F_x(P,Q).
\end{equation}
Figure~\ref{fig:replicasort} shows a sort of two lines at once.

On a fixed loopless graph we can likewise update each edge so that it points from the lower level to the higher one and keeps its direction on ties. Both the set of all orientations and its acyclic subset are closed under this action.

Only the order of the occupied levels matters for the result. For an ordered partition $\pi=(B_1,\ldots,B_k)$ of $V$ into nonempty blocks, let $P_\pi$ be the concatenation of the induced diagrams in block order. Grouping the assignments by their occupied levels, we find
\begin{equation}
\begin{aligned}
 F_x(P,Q)&=\sum_{\pi:P_\pi=Q}\binom{x}{|\pi|},\\
 R(P,Q)&=[x]F_x(P,Q)=\sum_{\pi:P_\pi=Q}\frac{(-1)^{|\pi|-1}}{|\pi|}.
\end{aligned}
 \label{eq:m1}
\end{equation}
The second line is the labeled mixing prescription of the replica trick~\cite{replica,gardi}, and exponentiation also follows from a recursion on the diagrams~\cite{mss}. Here $x$ counts the available levels~\cite{white}, and not the occupied ones~\cite{dukes}.

Sorting twice amounts to sorting once by an ordered pair of labels, with the second one as the primary key \cite{gardi,dukes}. Thus
\begin{equation}\label{eq:compose}
 F_x F_y=F_{xy},\qquad F_1=I .
\end{equation}
The coefficients of $F_x$ are therefore projectors,
\begin{equation}\label{eq:adams}
 F_x=\sum_{j=1}^n x^j\Pi_j,\qquad \Pi_i\Pi_j=\delta_{ij}\Pi_j ,
\end{equation}
and in particular $R^2=R$ \cite{gardi}, \cite[Thm.~24]{dw}. On the acyclic diagrams this orthogonality also follows from the Adams element of the braid arrangement~\cite[Sec.~12.5.3, Prop.~12.58 and Lemma~12.59]{topics}, whose first Eulerian idempotent appears in the directed-tree weights~\cite[Eqs.~(38)--(40)]{mac}.

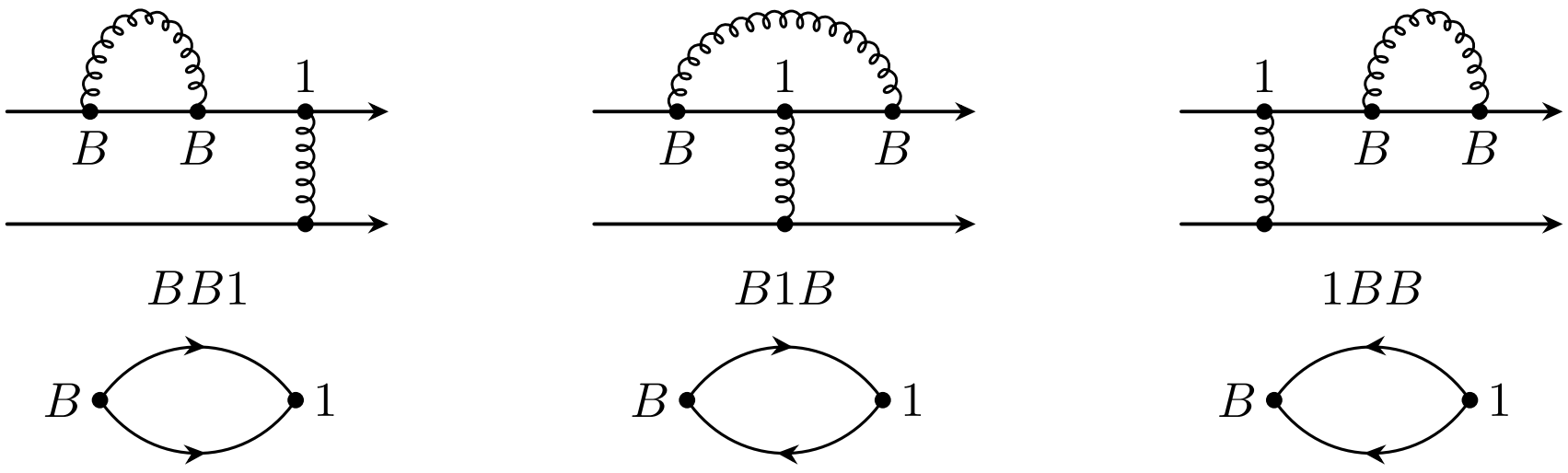
\begin{figure}[!ht]
\centering
\begin{tikzpicture}[web]
\foreach \X/\lft/\rgt/\midpt/\word/\i/\j in {0/-22/0/22/BB1/1/1,120/-22/22/0/B1B/1/-1,240/0/22/-22/1BB/-1/-1}{
 \begin{scope}[shift={(\X,0)}]
 \draw[rail] (-39,0)--(39,0);
 \draw[rail] (-39,-23)--(39,-23);
 \draw[gluon] (\lft,0) .. controls (\lft,25) and (\rgt,25) .. (\rgt,0);
 \draw[gluon] (\midpt,0)--(\midpt,-23);
 \foreach \x in {\lft,\rgt}{\webdot{\x,0}\node[below=2.6pt] at (\x,0) {$B$};}
 \webdot{\midpt,0}\webdot{\midpt,-23}
 \node[above=2.6pt] at (\midpt,0) {$1$};
 \node at (0,-36) {$\word$};
 \webpair{-59}{B}{1}{\i}{\j}
 \end{scope}}
\end{tikzpicture}
\caption{\label{fig:boom}In the boomerang web both comparisons come from the same line.}
\end{figure}

We can see how this works with two pieces $B$ and $1$. On their common line $B$ occurs twice, in a fixed internal order. Figure~\ref{fig:boom} shows the three words of the boomerang web~\cite[Sec.~3.2]{boom} $BB1$, $B1B$ and $1BB$. The middle word has a directed cycle $B\to1\to B$. No total order of the pieces can satisfy both of its comparisons. A replica sort can still keep this word, but only if the two pieces tie.

In the order above there are $x$ ties and $\binom{x}{2}$ strict orders in either direction. We find
\begin{equation}\label{eq:firstexample}
 F_x=xI+\binom{x}{2}
 \begin{pmatrix}1&0&1\\1&0&1\\1&0&1\end{pmatrix},
 \qquad
 R=[x]F_x=\frac12
 \begin{pmatrix}1&0&-1\\-1&2&-1\\-1&0&1\end{pmatrix}.
\end{equation}
The two outer rows are opposite, and the middle row is independent of both. The two total orders of the pieces thus give one mixing direction, while the full matrix has rank two.

For a single gluon returning to a line in an irreducible representation, two adjacent ends give the quadratic Casimir. With $\Col(BB1)=\Col(1BB)=X$ and $\Col(B1B)=Y$, we have
\begin{equation}\label{eq:onegluon}
 R\Col=(0,Y-X,0)^{\mathsf T}.
\end{equation}
The direction that the total orders miss can thus be the only one that the color sees. To find this color, we write $T_a$ for an orthonormal basis of the Lie algebra in the chosen representation and $Z$ for the insertion of piece $1$. Suppressing the other end of that exchange, we obtain
\begin{equation}
 Y-X=\sum_a T_a Z T_a-\sum_a T_a^2 Z
     =-\tfrac12\sum_a[T_a,[T_a,Z]] .
\end{equation}
Here we have used that the quadratic Casimir commutes with $Z$. An ordinary double commutator is enough to detect the middle row.

\subsection{The general master formula and the mixing rows}\label{sub:general}
We now give every comparison $e$ of $P$ its own variable $\beta_e$, including parallel comparisons. A sort either keeps a comparison or reverses it, and we weigh the two cases by $\beta_{e,\pm}=(\beta_e\pm1)/2$. If $b_\pi(i)$ denotes the position of the block of $i$ in the ordered partition $\pi$, the weight of $e:i\to j$ is
\begin{equation}
 u_e(\pi)=
 \begin{cases}
 \beta_{e,+},& b_\pi(j)<b_\pi(i),\\
 \beta_{e,-},& b_\pi(i)\le b_\pi(j).
 \end{cases}
\end{equation}
The plus sign stands for a reversal, and a tie keeps the comparison. The general master formula~\cite{hopf} gives
\begin{equation}\label{eq:master}
 \omega_c(P;\boldsymbol\beta)
 =\sum_\pi \frac{(-1)^{|\pi|-1}}{|\pi|}
        \prod_e u_e(\pi).
\end{equation}
This connected coefficient vanishes on disconnected graphs. It is the linear term of the weighted order polynomial~\cite{hopf},
\begin{equation}
 \Phi_P(x;\boldsymbol\beta)=
 \sum_\pi\binom{x}{|\pi|}\prod_e u_e(\pi),\qquad
 [x]\Phi_P=\omega_c(P;\boldsymbol\beta).
\end{equation}

Let $A(P,Q)$ be the set of preserved comparisons and $B(P,Q)$ the set of reversed ones, and let
\begin{equation}
 M_{PQ}(\boldsymbol\beta)=
 \prod_{e\in A(P,Q)}\beta_{e,-}\prod_{e\in B(P,Q)}\beta_{e,+}.
\end{equation}
For every labeled source, including one with directed cycles, we find
\begin{equation}\label{eq:rowmaster}
\begin{aligned}
 \Phi_P(x;\boldsymbol\beta)&=\sum_Q F_x(P,Q)M_{PQ}(\boldsymbol\beta),\\
 \omega_c(P;\boldsymbol\beta)&=\sum_Q R(P,Q)M_{PQ}(\boldsymbol\beta).
\end{aligned}
\end{equation}
In particular, let $\beta_e^{PQ}=-1$ on $A(P,Q)$ and $+1$ on $B(P,Q)$. Then
\begin{equation}\label{eq:rowcorner}
 R(P,Q)=(-1)^{|A(P,Q)|}\omega_c(P;\boldsymbol\beta^{PQ}).
\end{equation}

To see this, we note that the product of edge weights is $M_{PQ}$ for every partition with $P_\pi=Q$. Grouping the partitions in $\Phi_P$ by their targets, we obtain the first line from Eq.~\eqref{eq:m1}. Its linear term is the second. At $\boldsymbol\beta^{PQ}$ a preserved comparison contributes $-1$ and a reversed one contributes $1$. Since the internal orders are fixed, any other target differs from $Q$ on at least one comparison, and its product vanishes.

We return to the words $BB1$, $B1B$ and $1BB$ of Fig.~\ref{fig:boom}. We number the ends of $B$ in their fixed order and write $a_i=(\beta_i-1)/2$ and $b_i=(\beta_i+1)/2$ for their comparisons with $1$. The partition with one block has weight one, and the two orders of distinct blocks each have weight $-1/2$. For $BB1$ a strict order reverses either both comparisons or neither. For $B1B$ each strict order reverses exactly one. Thus
\begin{equation}\label{eq:boompoly}
\begin{aligned}
 \omega_c(BB1)=\omega_c(1BB)
    &=\tfrac12(a_1a_2-b_1b_2)=-\tfrac14(\beta_1+\beta_2),\\
 \omega_c(B1B)
    &=a_1a_2-\tfrac12(a_1b_2+b_1a_2)
      =\tfrac12-\tfrac14(\beta_1+\beta_2).
\end{aligned}
\end{equation}
The outer polynomials coincide, and yet their rows are opposite. This is because each polynomial measures reversals from its own source. For $B1B$ the three targets require $(-,+)$, $(-,-)$ and $(+,-)$, respectively. Including the sign in Eq.~\eqref{eq:rowcorner}, we find
\begin{equation}
 R(B1B,:) = \big(-\tfrac12,1,-\tfrac12\big).
\end{equation}
For either outer source, reversing a single comparison gives zero. Preserving both gives $1/2$ and reversing both gives $-1/2$. We thus recover Eq.~\eqref{eq:firstexample}.

The extra constant in Eq.~\eqref{eq:boompoly} comes from the two opposed comparisons. No total order of $B$ and $1$ can give $B1B$.

\subsection{The special master formula and descents}\label{sub:special}
A source without directed cycles admits a linear extension, which is a total order of the pieces in which every arrow points forward. We write $\LE(P)$ for the set of these orders. For such sources we can use the acyclic, or special, master formula~\cite{hopf}.

We choose one order $\lambda\in\LE(P)$ as a reference. For a word $\sigma$ listing the $n$ pieces, let $d_\lambda(\sigma)$ count the descents in their $\lambda$-ranks, and let $Q_\sigma$ be the diagram induced by $\sigma$. The special formula is
\begin{equation}\label{eq:special}
 \omega_c(P;\boldsymbol\beta)
  =\sum_{\sigma\in S_V}c_{d_\lambda(\sigma)}
      M_{P Q_\sigma}(\boldsymbol\beta),\qquad
 c_d=\frac{(-1)^d}{n\binom{n-1}{d}} .
\end{equation}
To see this, we number the vertices in decreasing order along $\lambda$. This changes the descent number to $k=n-1-d_\lambda(\sigma)$, and we have $(-1)^{n-1-k}=(-1)^{d_\lambda(\sigma)}$.

With this order we find for every target $Q$
\begin{equation}\label{eq:m4}
\begin{aligned}
 F_x(P,Q)&=\sum_{\sigma\in\LE(Q)}
       \binom{x+n-1-d_\lambda(\sigma)}{n},\\
 R(P,Q)&=\sum_{\sigma\in\LE(Q)} c_{d_\lambda(\sigma)} .
\end{aligned}
\end{equation}
The sums do not depend on $\lambda$. For a target with a directed cycle they are empty.

Indeed, at $\boldsymbol\beta^{PQ}$ only words in $\LE(Q)$ survive in Eq.~\eqref{eq:special}. Their common sign cancels in Eq.~\eqref{eq:rowcorner}, and we obtain the second line. For the first line we keep all replica levels and resolve ties in the order $\lambda$. The levels along $\sigma$ must then increase weakly, with a strict rise at each descent. From each level we subtract the number of descents before it. We are left with a weakly increasing sequence in $[x-d_\lambda(\sigma)]$ for sufficiently large $x$, and the first line follows by polynomial continuation. The sum does not depend on $\lambda$, because ties on each line keep the source order. A cyclic target has no such word.

On the diagonal, for distinct indecomposable exchanges, the formula for $R$ is known~\cite[Thm.~3.4, Eq.~(3)]{dukes}, \cite[Eq.~(10)]{webpos}. Off the diagonal it addresses an open question~\cite[Sec.~10, Question~(2)]{dukes} for acyclic diagrams on the same set of distinct exchanges. The source order $\lambda$ labels the exchanges in each target extension. By Eq.~\eqref{eq:m1} the coefficient of $\binom{x}{k}$ in $F_x$ counts surjective $k$-colorings taking $P$ to $Q$. The first line of Eq.~\eqref{eq:m4} is Stanley's count of order-preserving maps by descents~\cite{ordered}, with $Q$ as the poset and $\lambda$ as its labeling. When every two pieces are compared, it is the shuffle formula~\cite[Thm.~3]{bd}. The $c_d$ are the known coefficients in the logarithm of a time-ordered exponential~\cite{mielnik,strichartz}.

For hub webs we can also fix the replica level of the common exchange and count the two chains independently~\cite[Eqs.~(11) and~(20)]{white}. Equation~\eqref{eq:m4} groups the same assignments by target extensions, which shuffle the two chains on either side of the common exchange. A chain target has a single extension, and the sum reduces to~\cite[Eq.~(19)]{white}.

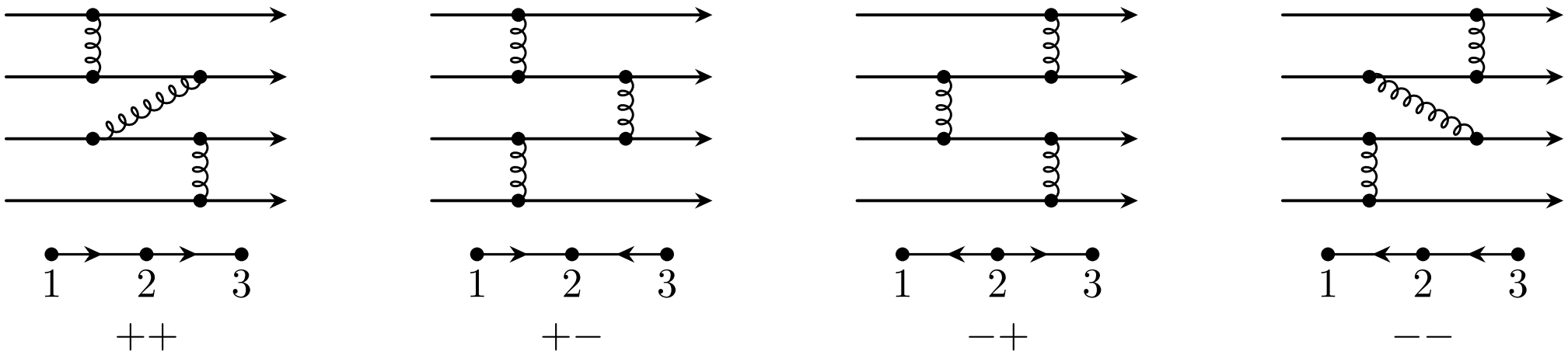
\begin{figure}[!ht]
\centering
\begin{tikzpicture}[web]
\foreach \X/\a/\b/\word in {0/-13/-13/{++},103/-13/13/{+-},206/13/-13/{-+},309/13/13/{--}}{
 \begin{scope}[shift={(\X,0)}]
 \foreach \Y in {0,-15,-30,-45}{\draw[rail] (-34,\Y)--(34,\Y);}
 \draw[gluon] (\a,0)--(\a,-15);
 \draw[gluon] ({-1*(\a)},-15)--(\b,-30);
 \draw[gluon] ({-1*(\b)},-30)--({-1*(\b)},-45);
 \webdot{\a,0}\webdot{{-1*(\b)},-45}
 \foreach \Y in {-15,-30}{\webdot{-13,\Y}\webdot{13,\Y}}
 \ifnum\a<0 \draw[prop] (-23,-58)--(0,-58);\else\draw[prop] (0,-58)--(-23,-58);\fi
 \ifnum\b<0 \draw[prop] (0,-58)--(23,-58);\else\draw[prop] (23,-58)--(0,-58);\fi
 \foreach \x/\j in {-23/1,0/2,23/3}{\webdot{\x,-58}\node[below=2.5pt] at (\x,-58) {$\j$};}
 \node at (0,-78) {$\word$};
 \end{scope}}
\end{tikzpicture}
\caption{\label{fig:four}The four diagrams of the $(1,2,2,1)$ web in the order used in $R$.}
\end{figure}

We now sort three exchanges and label them $1,2,3$ along a chain of four Wilson lines, which gives the $(1,2,2,1)$ web. The comparison graph is the path $1$--$2$--$3$. We order the four diagrams by the signs of the comparisons $(12,23)$ as $++,+-,-+,--$, with $+$ the increasing direction, as in Fig.~\ref{fig:four}.

Equation~\eqref{eq:m1} gives
\begin{equation}
 R=\frac16\begin{pmatrix}
 2&-2&-2&2\\-1&1&1&-1\\-1&1&1&-1\\2&-2&-2&2
 \end{pmatrix}.
\end{equation}
The two chains have diagonal $1/3$ and the forks $1/6$. The chain-to-fork entry is $-1/3$, in agreement with~\cite[Eqs.~(22)--(25)]{white}.

To see how the descents count, we take the chain $1\to2\to3$ to the fork $1\to2\leftarrow3$. The two target words $132$ and $312$ each have one descent relative to $123$, and each contributes $-1/6$ in Eq.~\eqref{eq:m4}. We can also sort directly. We need $f(1)\le f(2)$ and $f(3)<f(2)$, which leaves $j(j-1)$ choices for $f(2)=j$. Summing over $j$, we find $F_x=(x^3-x)/3$, whose linear term is $-1/3$.

\section{The weighted column rule}\label{sec:column}
Gardi, Smillie and White conjectured that a weighted sum over each column of the mixing matrix vanishes. We now prove this rule in three ways. We first sum the descent formula over the sources. We then compare the two ends of $F_x$. Last we average the contraction identity of the Magnus weights. There the weight of the column stands on both sides, and we can divide it out.

The weights in the column rule count total orders of the pieces. A total order $\lambda$ of the pieces restricts to each line. We keep the slots of each piece together in their fixed order and call the resulting diagram $P_\lambda$. The shrinking multiplicity of $P$ is the number of its preimages,
\begin{equation}\label{eq:shrink}
 s(P)=\#\{\lambda:P_\lambda=P\}=|\LE(P)|.
\end{equation}

This is the number of ways to shrink the pieces to the origin one after another. Indeed, the first piece that we can remove has no incoming comparison. Removing it deletes its slots, and repeating the test we find the minimal-element recursion for linear extensions. A directed cycle prevents complete removal, so $s(P)=0$ there. The sources with positive count are thus exactly those of Sec.~\ref{sub:special}.

For any function $h$ of the source diagram we therefore have
\begin{equation}\label{eq:push}
 \frac{1}{n!}\sum_P s(P)h(P)=\mathbb E_\lambda h(P_\lambda),
\end{equation}
where the order is uniform.

Only singleton blocks contribute to the last coefficient in Eq.~\eqref{eq:m1}. They forget the source and leave $s(Q)$ orders for each target. Hence
\begin{equation}\label{eq:top}
 [x^n]F_x=\frac{\1s^{\mathsf T}}{n!},
\end{equation}
where $\1$ is the column of ones.

\begin{theorem}[Weighted column rule]\label{res:column}
Fix the internal orders of $n>1$ labeled connected pieces, assign one replica level to each piece and preserve the source order on ties. With no extra diagram-dependent weights, the labeled web satisfies
\begin{equation}\label{eq:zerocol}
 s^{\mathsf T}F_x=x^n s^{\mathsf T},\qquad s^{\mathsf T}R=0.
\end{equation}
\end{theorem}

For the words $BB1,B1B,1BB$ of Fig.~\ref{fig:boom} the shrinking counts are $s^{\mathsf T}=(1,0,1)$. With the colors in Eq.~\eqref{eq:onegluon} we find
\begin{equation}
\begin{aligned}
 s^{\mathsf T}R&=R(BB1,:)+R(1BB,:)=0,\\
 \tC(B1B)&=\Col(B1B)-\tfrac12\big(\Col(BB1)+\Col(1BB)\big)=Y-X.
\end{aligned}
\end{equation}
The row that the shrinking counts leave out supplies the entire color contribution. For the chain of Fig.~\ref{fig:four} the counts are $s^{\mathsf T}=(1,2,2,1)$. There both the row sums and the weighted column sums of the mixing matrix vanish.

\subsection{Summing over descents}\label{sub:columnrule}
We can now sum the descent formula over the sources.

\begin{proof}
We keep the target $Q$ fixed. Weighting a source by $s(P)$ counts its choices of $\lambda$. By Eqs.~\eqref{eq:push} and~\eqref{eq:m4} we have
\begin{equation}
 \sum_P s(P)F_x(P,Q)
 =\sum_{\sigma\in\LE(Q)}
   \sum_{\lambda\in S_V}\binom{x+n-1-d_\lambda(\sigma)}{n}.
\end{equation}
As $\lambda$ varies at fixed $\sigma$, the ranks of $\sigma$ run through all permutations exactly once. The inner sum is thus
\begin{equation}\label{eq:descentcancel}
 \sum_{\tau\in S_n}\binom{x+n-1-\operatorname{des}(\tau)}{n}
 =x^n .
\end{equation}
To see this, we sort all $x^n$ assignments with a fixed tie order and collect them by the resulting word. There are $s(Q)$ terms in the outer sum, and none for a cyclic target. The linear term in $x$ gives the column rule.
\end{proof}
In particular $\sum_{\tau\in S_n}c_{\operatorname{des}(\tau)}=0$ for $n>1$. The general formula gives every row. The special formula gives every row that the shrinking counts test.

For an integer $a\ge2$ the matrix $F_a/a^n$ on the acyclic diagrams is the transition matrix of inverse $a$-shuffles on the acyclic orientations of the comparison skeleton~\cite[Sec.~5]{walks}. The first identity in Eq.~\eqref{eq:zerocol} says that $s/n!$ is its stationary distribution. The cyclic diagrams have $s(P)=0$, and no acyclic source can reach them.

\subsection{The two ends of the sort}\label{sub:ends}
The two ends of $F_x$ give a second proof. Comparing $[x^n]$ in $F_xF_y=F_{xy}$, we recover Eq.~\eqref{eq:zerocol}. The linear term in $y$ is the orthogonality of the last and first projectors, $\Pi_nR=0$ for $n>1$. Here the top coefficient tells us that the last projector is made of the shrinking counts. For $n=1$ the two degrees coincide and $R=(1)$.

\subsection{Averaging the contraction identity}\label{sub:redblue}\label{sub:average}
For the third proof we need the polynomial form of the two-color identity~\cite{hopf}. We keep the quotient first as in \cite{causal}. We will use two products, one on edge subsets and one on vertex splits.

For a red--blue graph $K$, let $\widehat K$ be the directed graph in which we reverse all blue arrows and forget the colors. Let $\mathsf P_x(K)$ count the maps to $[x]$ that increase strictly on red arrows and decrease weakly on blue ones. On connected inputs we define $\omega(K)=[x]\mathsf P_x(K)$, and we extend $\omega$ by products over weak components. Isolated vertices have weight one. For a directed graph $L$ and a colored graph $K$ we also define
\begin{equation}
 e_0(L)=\frac{|\LE(L)|}{|V(L)|!},\qquad
 b(K)=\1\{K\text{ has no red edge}\}.
\end{equation}
Here $\1\{\cdots\}$ is one if the condition holds and zero otherwise. A directed cycle, including a loop, gives $e_0=0$. Let $E$ be the set of edges. For $S\subseteq E$ we write $K_S$ for the spanning subgraph with edge set $S$, and $K/S$ for the quotient by its weak components. We keep all unselected edges, including loops, and denote the vertex map by $q_S$. Thus $m_S=|V(K/S)|$ counts the components of $K_S$.

We now show that for every red--blue graph $K$
\begin{align}
 \mathsf P_x(K)&=\sum_{S\subseteq E}x^{m_S}e_0(\widehat{K/S})\,\omega(K_S),
 \label{eq:ordercontract}\\
 b(K)&=\sum_{S\subseteq E} e_0(\widehat{K/S})\,\omega(K_S).
 \label{eq:rbcontract}
\end{align}
The second line is the first at $x=1$. It is a convolution, in which we split a graph into a quotient and an extracted graph,
\begin{equation}
 (f*g)(K)=\sum_{S\subseteq E}f(K/S)\,g(K_S),\qquad
 \widetilde e_0*\omega=b,
\end{equation}
where $\widetilde e_0(K)=e_0(\widehat K)$. Reference~\cite{hopf} places the extracted graph first.

For the first line we use the product on vertex splits. Given a split $V=A\sqcup B$, let $p_Q(B,A)$ be one if every crossing arrow of $Q$ points from $B$ to $A$, and zero otherwise. With no crossing edges both orders are allowed. The Wick product on induced subgraphs is
\begin{equation}\label{eq:localwick}
 (f\diamond g)(K)=
 \sum_{A\sqcup B=V}p_{\widehat K}(B,A)\,f(K[A])g(K[B]).
\end{equation}
We allow empty parts, and the unit detects the empty graph. Either bracketing of a triple product counts the same ordered splits, with crossing arrows from later factors to earlier ones. For a vertex $v$ we set $(\dd_v f)(K)=\1_{\{v\in V(K)\}}f(K)$. This is a derivation, since a vertex of $K$ lies in exactly one part. We write $(\dd f)(K;v)=(\dd_v f)(K)$.

We split $x+y$ consecutive levels into the lower $y$ and the upper $x$. The lower levels belong to $B$ in \eqref{eq:localwick}, so $\mathsf P_{x+y}=\mathsf P_x\diamond \mathsf P_y$. Differentiating in $y$ at zero and using the unit $\mathsf P_0$, we obtain $\mathsf P_x=\exp_\diamond(xX)$, where $X=[x]\mathsf P_x$. Since $\mathsf P_x$ is a product over disjoint components, $X$ vanishes on disconnected inputs. An ordered product of $m$ such factors divides the vertices into connected induced blocks in an allowed order, and its factorial denominator gives $e_0$ of the quotient. Extracting all edges internal to the blocks, we find exactly this term. If we leave out an internal edge, it becomes a loop in the quotient and we get zero. This proves Eq.~\eqref{eq:ordercontract}, including for parallel comparisons.

We now fix the target diagram $Q$ and let the source vary. For each source $P$ we form $K(P,Q)$ by reversing the arrows of $P$ and coloring agreements with $Q$ blue and disagreements red. These colors are the opposite of those in Eq.~\eqref{eq:newtable}, since the arrows are reversed as well. Thus $\widehat{K(P,Q)}=Q$. A comparison $i\to j$ of $Q$ permits equal replica levels precisely when $P$ already has $i$ before $j$. Consequently
\begin{equation}\label{eq:unmarkedbridge}
 F_x(P,Q)=\mathsf P_x(K(P,Q)).
\end{equation}
For example, an agreement on $i\to j$ gives a blue $j\to i$ and hence $f(i)\le f(j)$. A disagreement gives a red $i\to j$ and $f(i)<f(j)$. By Eq.~\eqref{eq:rowmaster} the right side of Eq.~\eqref{eq:unmarkedbridge} is also $(-1)^{|A(P,Q)|}\Phi_P(x;\boldsymbol\beta^{PQ})$. Each blue comparison accounts for one minus sign in the general master formula.

For a total order $\lambda$ we write $K_\lambda(Q)=K(P_\lambda,Q)$. Comparing each edge with $\lambda$, we can form this graph for any directed multigraph $Q$. We color every loop red. We do not assume that $Q$ is acyclic. On a connected comparison graph Eq.~\eqref{eq:unmarkedbridge} gives $R(P,Q)=\omega(K(P,Q))$, and the following average is $(s^{\mathsf T}R)(Q)/n!$.

\begin{figure}[!ht]
\centering
\begin{tikzpicture}[web19]
\foreach \x/\name in {0/{\lambda},74/{K_\lambda(Q)},179/{\widehat{K_\lambda/S}},
  287/{(K_\lambda)_S},374/{\omega((K_\lambda)_S)}}{
  \node[wmBase] at (\x,26) {$\name$};}
\foreach \i/\word in {0/123,1/213}{
  \begin{scope}[shift={(0,-44*\i)}]
    \node at (0,0) {$\word$};
    \foreach \x in {74,287}{
      \begin{scope}[shift={(\x,0)}]
        \ifnum\i=0
          \draw[wmCmp,webblue] (0,0)--(-31,0);
        \else
          \draw[wmCmp,webred] (-31,0)--(0,0);
        \fi
        \ifnum\x=74
          \draw[wmCmp,webblue] (31,0)--(0,0);
        \fi
        \foreach \u/\lab in {-31/1,0/2,31/3}{
          \node[wmDot] at (\u,0) {} node[below=3pt] at (\u,0) {$\lab$};}
      \end{scope}}
    \node[font=\large] at (130,0) {$\longmapsto$};
    \draw[wmCmp] (158,0)--(200,0);
    \node[wmDot] at (158,0) {} node[below=3pt] at (158,0) {$12$};
    \node[wmDot] at (200,0) {} node[below=3pt] at (200,0) {$3$};
    \node at (229,0) {$\otimes$};
    \node at (374,0) {\ifnum\i=0 $+\tfrac12$\else $-\tfrac12$\fi};
  \end{scope}}
\end{tikzpicture}
\caption{\label{fig:extraction}For $Q=1\to2\to3$ and $S=\{12\}$, the same quotient occurs with opposite weights.}
\end{figure}
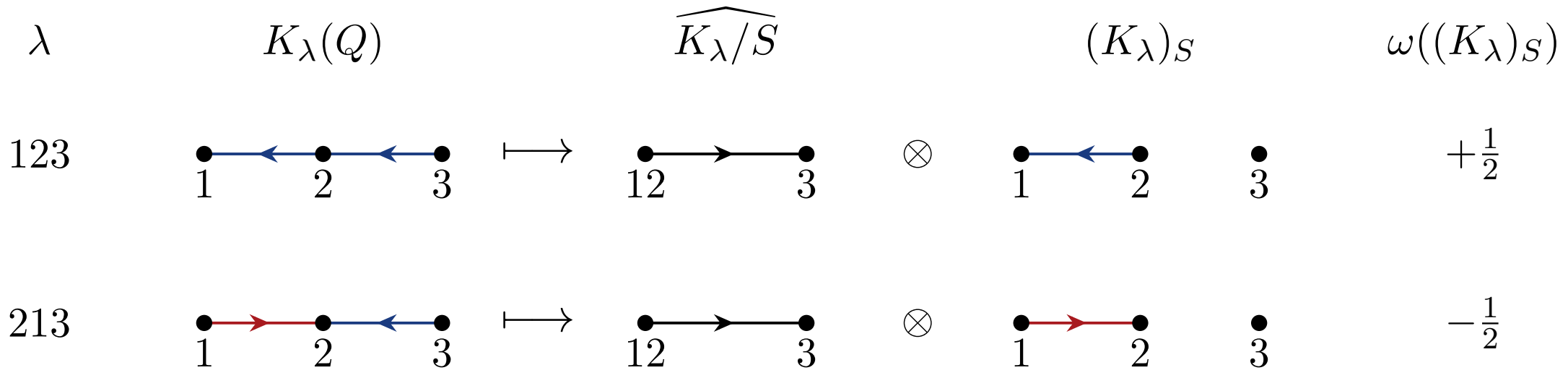

This gives the third proof of Theorem~\ref{res:column}. We show directly that the average of the Magnus weight is the unit $\varepsilon_*$ of the convolution,
\begin{equation}\label{eq:avgomega}
 \Omega(Q):=\mathbb E_\lambda\omega(K_\lambda(Q))
      =\varepsilon_*(Q),\qquad
 \varepsilon_*(Q)=\1\{E(Q)=\varnothing\}.
\end{equation}
For every $S$ we have
\begin{equation}
 \widehat{K_\lambda(Q)/S}=Q/S,\qquad
 (K_\lambda(Q))_S=K_\lambda(Q_S).
\end{equation}
By the first equality the quotient does not depend on $\lambda$ at all. In the second, $Q_S$ still has all $n$ vertices (Fig.~\ref{fig:extraction}). We can therefore average the second factor of Eq.~\eqref{eq:rbcontract} alone. The graph $K_\lambda(Q)$ is all blue precisely when $\lambda$ extends $Q$, and this happens with probability $e_0(Q)$. Thus
\begin{equation}\label{eq:averagecontract}
 (e_0*\Omega)(Q)
 =\sum_{S\subseteq E}e_0(Q/S)\,\Omega(Q_S)=e_0(Q).
\end{equation}
The weight $s(Q)/n!$ of the column is $e_0(Q)$ itself, and the same function stands on both sides. It factors over disjoint unions and is one on a single vertex. It is thus a character of the Hopf algebra of contractions, where a single vertex is the unit, and every character has an inverse. We cancel $e_0$ and find $\Omega=\varepsilon_*$.

We now average Eq.~\eqref{eq:ordercontract}. Only $S=\varnothing$ survives, and we obtain $\mathbb E_\lambda F_x(P_\lambda,Q)=x^n e_0(Q)$. By Eq.~\eqref{eq:push} this is the first identity in Eq.~\eqref{eq:zerocol}, and its linear term is the second. The argument also covers disconnected comparisons. In that case $R=0$ because $\mathsf P_x$ factors, whereas $\omega$ is the product of the component weights.

All three proofs evaluate the same expression,
\begin{equation}
 (\Pi_nF_x)(P,Q)=\mathbb E_\lambda \mathsf P_x(K_\lambda(Q))
 =e_0(Q)\sum_{\tau\in S_n}\binom{x+n-1-\operatorname{des}(\tau)}{n}
 =x^n e_0(Q).
\end{equation}
On the left the last projector acts on a sort. In the middle we average over the time orders, and on a connected graph the linear term is the average of the Magnus weights. On the right we count descents. The projector gives the shortest proof. The average is the one that we can also use with a mark (Sec.~\ref{sub:markedcol}).

\subsection{Identical pieces and connected correlators}\label{sub:identical}
So far every piece carries a label. For identical copies, let $\mathfrak S$ be the product of the permutation groups on the copies of each type. Every copy occupies a slot, so simultaneous relabeling acts freely. The unlabeled matrix $\bar R$ sums the target columns over each orbit. We can tell the pieces that we remove apart by their positions, so a representative has the physical shrinking count $s_{\rm phys}([P])$. This number is constant along the orbit, and we find
\begin{equation}\label{eq:orb}
 \bar s([P])=\sum_{Q\in[P]}s(Q)
            =|\mathfrak S|\,s_{\rm phys}([P]).
\end{equation}
For $n>1$ we sum Eq.~\eqref{eq:zerocol} over the target orbit and find $\bar s^{\mathsf T}\bar R=0$. We divide by the common orbit size and obtain the physical column rule.

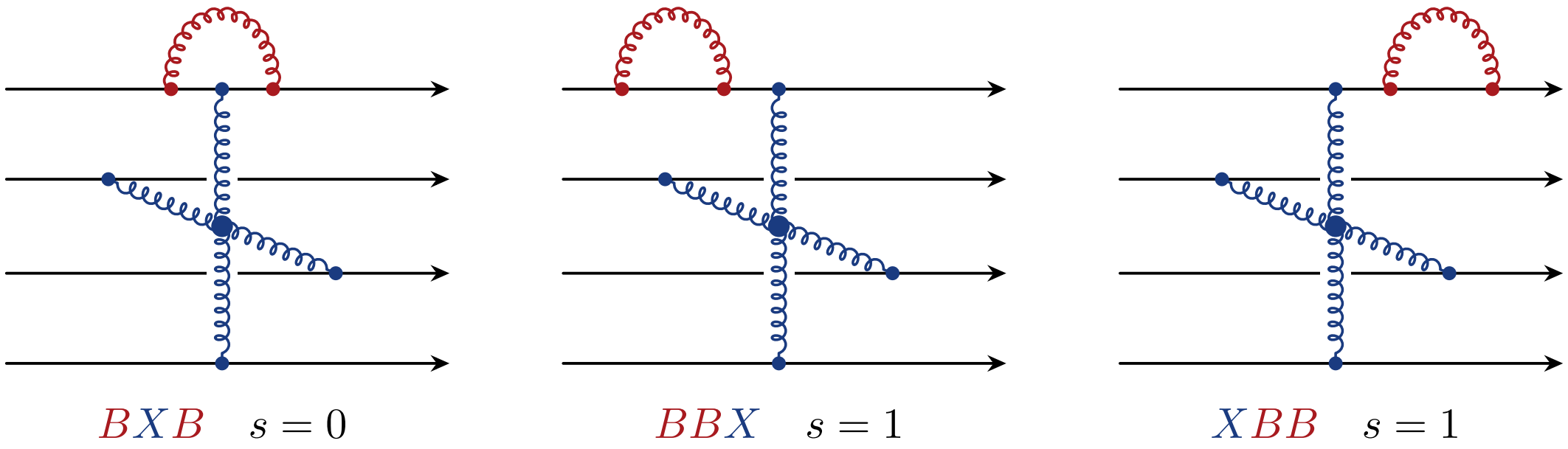
\begin{figure}[!ht]
\centering
\begin{tikzpicture}[web19]
\foreach \i/\bpos/\word/\num in {
   0/0/{\textcolor{webred}{B}\textcolor{webblue}{X}\textcolor{webred}{B}}/0,
   1/-27/{\textcolor{webred}{B}\textcolor{webred}{B}\textcolor{webblue}{X}}/1,
   2/27/{\textcolor{webblue}{X}\textcolor{webred}{B}\textcolor{webred}{B}}/1}{
  \begin{scope}[shift={(\i*142,0)}]
    \draw[wmRail] (-55,0)--(58,0);
    \begin{scope}[shift={(\bpos,0)}]
      \draw[wmGluon,webred,line width=.7pt]
          (-13,0) .. controls (-13,25) and (13,25) .. (13,0);
      \foreach \u in {-13,13}\fill[webred] (\u,0) circle (1.78pt);
    \end{scope}
    \foreach \v in {-23,-47,-70}\draw[wmRail] (-55,\v)--(58,\v);
    \foreach \v in {-23,-47}\fill[white] (-3.9,\v-1.4) rectangle (3.9,\v+1.4);
    \foreach \u/\v in {0/0,-29/-23,29/-47,0/-70}{
      \draw[wmGluon,webblue,line width=.67pt] (0,-35)--(\u,\v);
      \fill[webblue] (\u,\v) circle (1.78pt);}
    \fill[webblue] (0,-35) circle (2.76pt);
    \node[wmBase] at (0,-89) {$\word\quad s=\num$};
  \end{scope}}
\end{tikzpicture}
\caption{\label{fig:correlator}All four legs of $X$ share a replica label. Only a tie with $B$ keeps $BXB$ in place.}
\end{figure}

In the correlator web (Cweb) prescription \cite{renorm,cweb,agar24,five} one replica level belongs to a whole connected correlator. In particular, the external attachments of a three- or four-gluon vertex do not get separate levels. A sort shuffles distinct correlators and preserves the internal order of each. For example, take a four-point correlator $X$ meeting four lines once each, and a two-point correlator $B$ returning to their first line. In the order $BXB,BBX,XBB$ the shrinking counts are $0,1,1$~\cite[Fig.~4 and Eq.~(13)]{agar24} (Fig.~\ref{fig:correlator}). The two ends of $B$ remain in their order even in the obstructed diagram $BXB$.

If we distinguish several internal orders, each gives an invariant sector. A symmetry internal to a correlator that fixes its ordered slots acts trivially on these states, and a common normalization from that symmetry does not affect the identity. Exchanging whole identical copies is the separate operation in Eq.~\eqref{eq:orb}. For further identifications one must verify that sorting descends and use the induced weights. We have assumed no extra diagram-dependent reweighting, and no ultraviolet pole enters the proof.

\section{Marked rows}\label{sec:marked}
The rows of $R$ are fractions, and they are not independent. We now look for a basis that is easier to read. We mark one piece and keep it in the first block of the signed partition sum. The resulting matrices are integral and have the same row space as $R$. Directed reachability selects an integral basis of this space, and contraction gives the weighted columns of the marked matrices. For acyclic sources the entries are causal responses~\cite{causal}.

\subsection{Primitive rows}\label{sub:mark}

The column rule tests only sources that admit a total order. A diagram with a directed cycle has zero weight in that test but can still give an independent row. We now characterize the whole image, including these rows.

For a piece $v$ we define the integer matrix
\begin{equation}
 D_v(P,Q)=\sum_{\substack{\pi:P_\pi=Q\\ v\in B_1}}(-1)^{|\pi|-1}.\label{eq:m2}
\end{equation}
This is the first-block version of the pointed Dynkin operation~\cite[Sec.~14.5]{aguiar}. It acts on diagrams, and the composition nearest the origin comes first.

The mixing matrix is a logarithm, and the marked matrix is the logarithmic derivative that goes with it. To see this, let $X$ and $Y$ be maps that send a diagram to a combination of diagrams with the same pieces, and let $P|_A$ be the diagram induced on the pieces in $A$. We multiply two maps by splitting the pieces and concatenating the results on each line,
\begin{equation}\label{eq:wordproduct}
 (X*Y)(P)=\sum_{A\sqcup B=V}X(P|_A)\,Y(P|_B),\qquad
 (\partial_vX)(P)=\1_{\{v\in V\}}X(P).
\end{equation}
Here $V$ stands for the pieces of $P$, which may be any part of the web. For the identity map $I(P)=P$ the logarithm and the inverse are signed sums over ordered partitions, and we find
\begin{equation}\label{eq:logder}
 \log_*I(P)=\sum_QR(P,Q)\,Q,\qquad
 (\partial_vI*I^{*-1})(P)=\sum_QD_v(P,Q)\,Q .
\end{equation}
The Magnus weights and their responses come from the time evolution in the same two ways~\cite{causal}. The marked rows should therefore follow the arrows, just as the responses do. In Sec.~\ref{sub:reach} we shall see that they do so with or without a time order.

We read a row as a linear combination of diagrams. Its restriction to an ordered bipartition $A|B$ of the pieces records the pairs of induced diagrams, with multiplicities. The row is primitive if its restriction to every nontrivial $A|B$ vanishes.

The rows of $R$ and every $D_v$ are primitive. For all marks $v$ and $w$ we have
\begin{equation}\label{eq:common}
R D_v=R,\qquad D_v R=D_v,\qquad D_vD_w=D_v.
\end{equation}
In particular these operators have a common image on row vectors.

To see this, we note that assignments on the two parts are independent, so the row $F_x(P,:)$ restricts to $F_x(P|_A,:)\otimes F_x(P|_B,:)$. Both factors have zero constant term. The product has no linear term, and each row of $R$ is primitive.

For the rows of $D_v$ we fix the two ordered partitions that a global partition induces on $A$ and $B$. Suppose $v\in A$, so that the mark lies in the first induced $A$-block, and let the induced lengths $a,b$ be positive. The first global block is then either the first $A$-block alone or that block merged with the first $B$-block. To add up the rest, let $U(i,j)$ be the signed sum of all interleavings of two lists of lengths $i$ and $j$. We allow a simultaneous step and give each interleaving the weight $(-1)^{\#\text{steps}}$. In the interior we have
\begin{equation}
 U(i,j)=-U(i-1,j)-U(i,j-1)-U(i-1,j-1).
\end{equation}
With $U(i,0)=(-1)^i$ and $U(0,j)=(-1)^j$, this gives $U(i,j)=(-1)^{i+j}$. The two choices for the first block contribute $U(a-1,b)+U(a-1,b-1)=0$. The other location of $v$ is symmetric.

Finally, every primitive row is fixed on the right by $R$ and by any $D_v$. All ordered partitions of length at least two factor through a proper restriction, and the one-block term has coefficient one. This proves Eq.~\eqref{eq:common}, and the common image follows.

We will also need the marked matrix in all replica degrees, $H_v(x)=F_xD_v$. Since every nonconstant assignment splits a primitive row, such a row times $F_y$ is $y$ times itself. With Eq.~\eqref{eq:common} we thus obtain
\begin{equation}
 H_v(x) H_w(y)=yH_v(x),\qquad [x]H_v(x)=R .
\end{equation}
The mark enters the marked factorization but disappears from its linear term. The identities hold on labeled diagrams even when the comparison graph contains directed cycles.

\subsection{Reachability}\label{sub:reach}
An interaction contributes to an observable only if a path of arrows leads from one to the other. We apply the same test to the pieces of a web and write $\cB_v=\{P:u\rightsquigarrow v\text{ for all }u\in V\}$ for the diagrams in which every piece reaches $v$. This allows several vertices in the final strongly connected component. With the mark at $3$, only the first diagram of Fig.~\ref{fig:four} has every piece leading to it.

\begin{theorem}[A basis from reachability]\label{res:root}
If $P\notin\cB_v$, the row $D_v(P,:)$ vanishes. In general, let $A$ be the comparisons where $P,Q$ agree and $B$ the others, and orient every retained comparison as in $P$. For a subset $S$ of comparisons, $P_S\in\cB_v$ means that all vertices reach $v$ using only $S$. Then
\begin{equation}
 D_v(P,Q)=\sum_{T\subseteq B}(-1)^{|T|}
 \1\{P_{A\cup T}\in\cB_v\}. \label{eq:m3}
\end{equation}

Let $J_v$ embed the selected coordinates and let $C_v=D_v[\cB_v,:]$. Then
\begin{equation}\label{eq:pivotmatrix}
\begin{aligned}
 D_v&=J_v C_v,&\quad C_vJ_v&=I,\\
 R&=(RJ_v)C_v,& C_vRJ_v&=I.
\end{aligned}
\end{equation}
Thus $\rk R=|\cB_v|$ and $C_v$ is an integral basis of the projected row lattice, meaning the integral vectors in the rational row image. For two marks $v,w$ the change of basis $T_{v\leftarrow w}=C_vJ_w$ has an integer inverse, and $T_{v\leftarrow w}T_{w\leftarrow u}=T_{v\leftarrow u}$.
\end{theorem}
\begin{proof}
A level assignment producing $Q$ increases weakly on $A$ and decreases strictly on $B$, both along $P$. We expand the strict decrease by inclusion--exclusion against weak increase. Each term of \eqref{eq:m2} then becomes the signed count of surjective weakly increasing maps on $P_{A\cup T}$ with $v$ on the first level. The values must be equal on each strongly connected component, so we collapse these components. Let $r$ be the image of $v$ in the resulting poset.

We first count without the mark. The signed count $\sum(-1)^k$ over weak surjections to $k$ levels is $(-1)^m$ on an $m$-element antichain and zero otherwise. Indeed, the weak order polynomial is the sum of $\binom{x}{k}$ over the surjections, and at $x=-1$ order reciprocity gives $(-1)^m$ times the number of strict maps to one level. This includes the empty poset. Now the first level of a map counted in \eqref{eq:m2} is an ideal containing $r$. Its complement contributes only when it is an antichain, hence a subset of maximal elements avoiding $r$. Summing over these subsets, we find one precisely when $r$ is the sole maximal element. This proves \eqref{eq:m3}, including cyclic comparisons.

If some vertex fails to reach $v$ in the source, no retained subgraph in \eqref{eq:m3} restores that path, and the row vanishes. If $Q\in\cB_v$, consider a sort producing $Q$ with $v$ in its first block. Its levels increase weakly along every path to $v$, so there is only a single level. Hence $D_v(P,Q)=\delta_{PQ}$ on these columns. The two properties give the first pair of equations. The second pair follows from $RD_v=R$ and $D_vR=D_v$. Restricting to the selected columns, we read off integral coordinates for every integral vector in the image.

The rows of $C_v$ thus give a basis of the image on row vectors. Inserting $D_w=J_wC_w$ into $D_vD_w=D_v$, we obtain the composition law. Since $C_vJ_v=I$, the inverse of $T_{v\leftarrow w}$ is $T_{w\leftarrow v}$.
\end{proof}

Without directed cycles our basis is the Dynkin basis of Aguiar and Mahajan~\cite[Prop.~14.16]{topics} (Appendix~\ref{app:dynkin}). For an acyclic source, Eq.~\eqref{eq:m3} is the deletion formula for the responses~\cite{causal}, where a retained cycle never counts. Here it counts as long as every piece reaches $v$. The same sum is known from network reliability~\cite{satprab,sathag}. If each comparison in $B$ survives with its own probability, it is, up to a sign, the coefficient of their product in the probability that every piece reaches $v$.

For the three exchanges of Fig.~\ref{fig:four} the root $2$ selects the single row $+-$, with $C_2=(-1,1,1,-1)$. The whole matrix is the second column of $R$ times $C_2$, and its weighted column sums vanish. By contrast $s^{\mathsf T}D_2=2C_2$. We will find out in Sec.~\ref{sub:markedcol} what this integer row counts.

\begin{figure}[!ht]
\centering
\begin{tikzpicture}[web19]
\foreach \k/\a/\b/\c/\sval in {0/1/1/1/1,1/0/1/1/1,2/1/0/1/0,3/0/1/0/0}{
  \begin{scope}[shift={(\k*106,0)}]
    \coordinate (L) at (-33,0);
    \coordinate (R) at (33,0);
    \coordinate (T) at (0,54);
    \foreach \u/\v/\sense in {L/R/\a,L/T/\b,R/T/\c}{
       \ifnum\sense=1
         \draw[wmSide] ($(\u)!.065!(\v)$)--($(\u)!.935!(\v)$);
       \else
         \draw[wmSide] ($(\v)!.065!(\u)$)--($(\v)!.935!(\u)$);
       \fi}
    \foreach \u/\v/\w/\col in {L/R/T/black,R/T/L/black,T/L/R/webred}{
       \coordinate (i) at ($(\u)!.300!(\v)$);
       \coordinate (j) at ($(\u)!.300!(\w)$);
       \draw[wmGluon,\col,line width=.65pt] (i)
          .. controls ($(i)!.357!-30:(j)$) and ($(j)!.357!30:(i)$) .. (j);
       \fill[\col] (i) circle (1.7pt) (j) circle (1.7pt);}
    \node[webred] at (0,60) {$3$};
    \node at (-36,7) {$1$};
    \node at (36,7) {$2$};
    \draw[wmPass] (0,-7)--(0,-21);
    \coordinate (L) at (-22,-78);
    \coordinate (R) at (22,-78);
    \coordinate (T) at (0,-42);
    \foreach \u/\v/\sense in {L/R/\a,L/T/\b,R/T/\c}{
       \ifnum\sense=1
         \draw[wmCmp] (\u)--(\v);
       \else
         \draw[wmCmp] (\v)--(\u);
       \fi}
    \node[wmDot] at (L) {} node[left=3pt] at (L) {$1$};
    \node[wmDot] at (R) {} node[right=3pt] at (R) {$2$};
    \node[wmRoot] at (T) {} node[webred,above=4.3pt] at (T) {$3$};
    \node[wmBase] at (0,-98) {$s=\sval$};
  \end{scope}}
\end{tikzpicture}
\caption{\label{fig:triangle}In all four diagrams every piece reaches $3$. Only the first two have a time order.}
\end{figure}
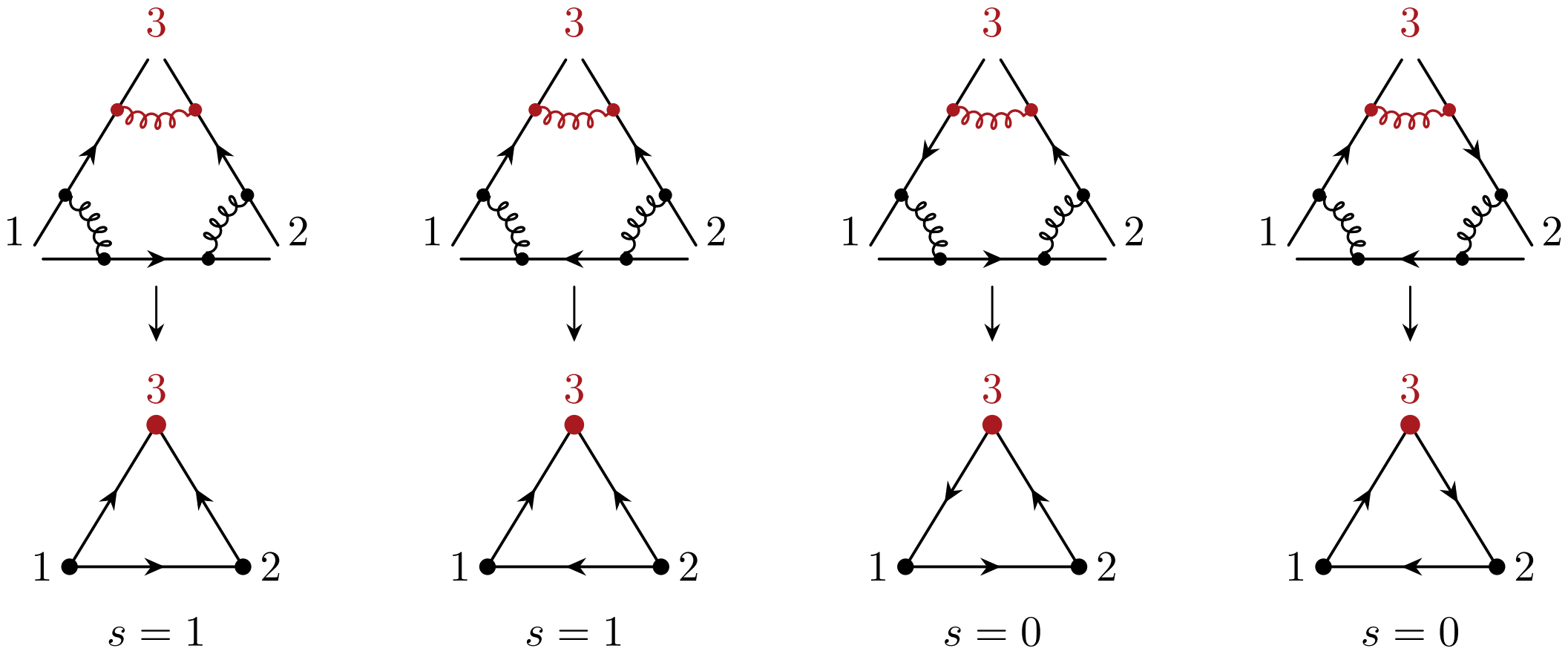

We now compare three pieces pairwise on separate lines, so that all eight orientations of a triangle occur. The six acyclic diagrams are the possible total orders, and the other two are directed cycles. Both cycles reach every root (Fig.~\ref{fig:triangle}), and we find
\begin{equation}
 \rk R_{\rm acyclic}=2,\qquad \rk R_{\rm full}=2+2=4 .
\end{equation}
The first two rows belong to the time orders of a triangle that one observable sees~\cite{causal}. For a cyclic source, a return to itself forces all labels to tie, so its diagonal entry is one. Its shrinking multiplicity is zero nevertheless. The acyclic arrangement alone misses two dimensions of the row space.

\subsection{The signed spider and the marked columns}\label{sub:markedcol}
To find the weighted columns of $D_v$, we evaluate $H_v(x)=F_xD_v$ by contraction. The mark then starts a signed count on the quotient.

Let $L$ be a directed graph on $m$ vertices. We start at $r$ and add the other vertices one by one, in any order. At each step the new vertex must have at least one edge to the preceding set. The step has sign $+1$ if all these arrows point into the preceding set and $-1$ if they all point out. A missing or mixed join gives zero. We multiply the step signs, sum over orders and call the result $\Gamma_r(L)$. A loop gives zero, and a singleton without loops gives one.

In the normalization of \cite{causal} the signed spider is
\begin{equation}\label{eq:growth}
 \cS(K;r)=\frac{(-1)^m}{m!}\,\Gamma_r(\widehat K).
\end{equation}
Each of the $m-1$ joins supplies its growth sign. The factor $(-1)^m/m!$ comes from the exponential expansion at negative parameter below. This coefficient differs from the refined spider factor~\cite{hopf}. When we use an uncolored graph as a colored input, all its edges are red.

With $K=K(P,Q)$, the marked web polynomial is
\begin{align}
 (F_xD_v)(P,Q)
   &=\sum_{S\subseteq E}\frac{x^{m_S}}{m_S!}
       \Gamma_{q_Sv}(Q/S)\,\omega(K_S).
       \label{eq:markcontract}
\end{align}
Its coefficient of $x$ is $R(P,Q)$ for every $v$.

To see this, we start from the operation $\dd$. It puts a mark on the block containing the specified vertex. In the sum over the outer partition of Eq.~\eqref{eq:m2}, all comparisons between blocks must agree with $Q$. Within a block the first sort gives $\mathsf P_x$ of the induced colored graph. The marked first block is rightmost in the $\diamond$ convention. The remaining blocks give the geometric series for the inverse of $\mathsf P_x$, which is $\mathsf P_{-x}$. Hence the entry is $(\mathsf P_{-x}\diamond\dd \mathsf P_x)(K;v)$.

We now differentiate the exponential series in the marked slot. Equivalently, $Y=\mathsf P_{-x}\diamond\dd \mathsf P_x$ satisfies
\begin{equation}
 \partial_xY=\dd X+Y\diamond X-X\diamond Y,\qquad Y(0)=0.
\end{equation}
Each commutator joins a connected block to the marked blocks already present. A block pointing into that set contributes $+1$, and a block pointing out contributes $-1$. A missing join cancels, and a mixed join is forbidden in both products. Iterating, we find $x^m/m!$ times the signed count on $m$ blocks. The induced-block argument of Eq.~\eqref{eq:ordercontract} then gives Eq.~\eqref{eq:markcontract}. At $m=1$ the two expansions agree. For disconnected inputs with more than one component both linear coefficients vanish.

For any colored graph $K$ on $n$ vertices, let $U_t(K)=(-1)^n\mathsf P_{-t}(K)$. The signs multiply across a vertex split, so $U_t^{\diamond-1}=U_{-t}$. We define the response by
\begin{equation}\label{eq:htranslate}
\begin{aligned}
 H(t;K,v)&=(U_{-t}\diamond\dd U_t)(K;v),\\
 H_\omega(K;v)&=H(1;K,v),\\
 (F_xD_v)(P,Q)&=(-1)^nH(-x;K,v).
\end{aligned}
\end{equation}
The last line holds for $K=K(P,Q)$, as we have just seen. Substituting $-t$ for $x$ in the commutator calculation above, we get a factor $(-t)^{m_S}/m_S!$ on the quotient. Thus for arbitrary $K$,
\begin{equation}\label{eq:localresponse}
 H(t;K,v)=(-1)^n\sum_{S\subseteq E}
 t^{m_S}\cS(K/S;q_Sv)\,\omega(K_S).
\end{equation}
Here $\widehat{K/S}=\widehat K/S$, including any retained loops. This is the response formula~\cite{causal}, derived directly in the present conventions.

We can now sum the columns. For a labeled mark $v$ and any target $Q$ we find
\begin{equation}\label{eq:markedone}
 \sum_P s(P)D_v(P,Q)=\Gamma_v(Q)=(-1)^n n!\,\cS(Q;v).
\end{equation}

We compare $[x^n]$ in Eq.~\eqref{eq:markcontract}. By Eq.~\eqref{eq:top} the left side gives $(s^{\mathsf T}D_v)(Q)/n!$. On the right every nonempty extraction merges at least two vertices, since comparison edges join distinct pieces. Only the empty extraction remains, and it gives $\Gamma_v(Q)/n!$.

Multiplying Eq.~\eqref{eq:zerocol} by $D_v$, we obtain the full polynomial,
\begin{equation}\label{eq:markedcol}
 \sum_P s(P)(F_xD_v)(P,Q)=x^n\Gamma_v(Q).
\end{equation}

The contraction average of Sec.~\ref{sub:average} gives the same sum. The mark $v$ moves to $q_Sv$ on the quotient. If $a$ depends only on the directed quotient after blue reversal and on that mark, we can pull the quotient factor out of the average term by term. Equation~\eqref{eq:avgomega} then gives
\begin{equation}\label{eq:anytest}
 \mathbb E_\lambda\!
 \sum_{S\subseteq E}a(Q/S,q_Sv)\,\omega((K_\lambda)_S)
       =a(Q,v).
\end{equation}
For $a(L,r)=x^m\Gamma_r(L)/m!$ with $m=|V(L)|$ we recover Eq.~\eqref{eq:markedcol}. For identical pieces we keep the mark or restrict the relabeling group to its stabilizer.

\begin{figure}[!ht]
\centering
\begin{tikzpicture}[web19]
\foreach \k/\v/\ord/\old/\sgnA/\sgnB in {
  0/1/123/1/-/-,1/2/213/1/+/-,2/2/231/2/+/-,3/3/321/2/+/+}{
 \begin{scope}[shift={(108*\k,0)}]
   \foreach \j in {1,2}{
     \ifnum\j=\old\def\col{black}\else\def\col{webgray}\fi
     \draw[wmCmp,\col] (35*\j-70,0)--(35*\j-35,0);
     \node[\col] at (35*\j-52.5,10)
           {\ifnum\j=1 $\sgnA$\else $\sgnB$\fi};}
   \foreach \j in {1,2,3}{
     \ifnum\j=\v
       \node[wmRoot] at (35*\j-70,0) {} node[below=3pt,webred] at (35*\j-70,0) {$\j$};
     \else
       \node[wmDot] at (35*\j-70,0) {} node[below=3pt] at (35*\j-70,0) {$\j$};
     \fi}
   \node[wmBase] at (0,-32) {$\ord$};
 \end{scope}}
\foreach \x/\len/\v/\w in {0/40/1/1,162/94/2/-2,324/40/3/1}{
  \draw[line width=.57pt,decorate,decoration={brace,mirror,amplitude=4.2pt}]
    (\x-\len,-39)--(\x+\len,-39);
  \node[wmBase] at (\x,-59) {$\Gamma_{\v}=\w$};}
\end{tikzpicture}
\caption{\label{fig:growth}We start at the red vertex and add the black edge before the gray one.}
\end{figure}
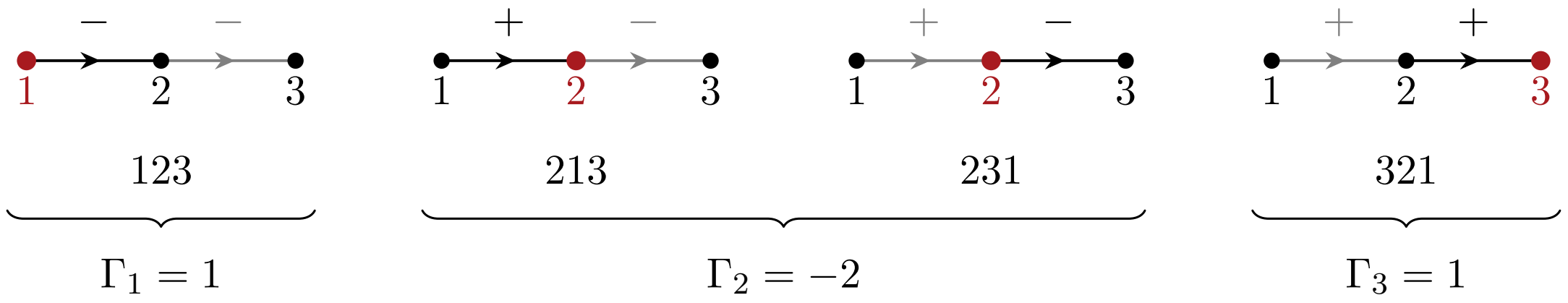

For a path with target $Q=1\to2\to3$ only the order $123$ contributes at $v=1$. Both joins point out, and we get $+1$. Starting at $2$, the orders $213$ and $231$ each give $-1$. Starting at $3$ gives $+1$ (Fig.~\ref{fig:growth}). Thus
\begin{equation}\label{eq:pathmarks}
 (\Gamma_1,\Gamma_2,\Gamma_3)=(1,-2,1).
\end{equation}
The middle value is the first entry of $2C_2$ in Sec.~\ref{sub:reach}. For any $n>1$, summing $\Gamma_v(Q)$ over $v$ gives zero. Interchanging the first two vertices of each growth order reverses just the first sign and pairs all nonzero terms.

\subsection{Causal responses}\label{sub:timeorder}
We now return to the graphs whose arrows follow a time order~\cite{hopf,causal}. An acyclic source supplies the time order, and the target supplies the colors.

Let $P$ be acyclic. Let $G(P,Q)$ have the arrows of $P$, colored red where $Q$ agrees and blue where it disagrees. For every target $Q$ we find
\begin{equation}\label{eq:response}
 (F_xD_v)(P,Q)=H\big(x;G(P,Q),v\big),\qquad
 D_v(P,Q)=H_\omega\big(G(P,Q);v\big).
\end{equation}
If the comparison graph is connected, then
\begin{equation}\label{eq:weighttable}
 R(P,Q)=(-1)^{n+1}\omega\big(G(P,Q)\big).
\end{equation}

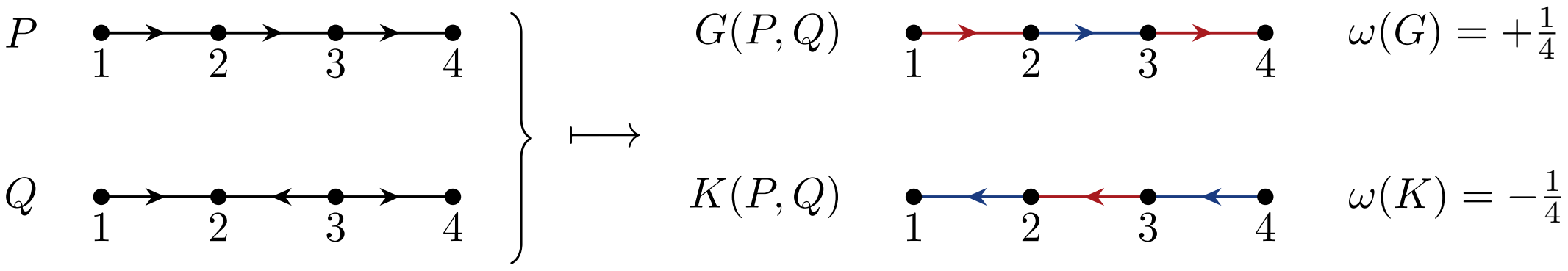
\begin{figure}[!ht]
\centering
\begin{tikzpicture}[web19]
\foreach \y/\lab/\d in {0/P/1,-42/Q/0}{
  \node[anchor=east] at (-15,\y) {$\lab$};
  \foreach \i in {0,1,2}{
    \pgfmathtruncatemacro{\flip}{(\i==1)&&(\d==0)}
    \ifnum\flip=1
       \draw[wmCmp] (30*\i+30,\y)--(30*\i,\y);
    \else
       \draw[wmCmp] (30*\i,\y)--(30*\i+30,\y);
    \fi}
  \foreach \i in {1,2,3,4}{
    \node[wmDot] at (30*\i-30,\y) {}
      node[below=3pt] at (30*\i-30,\y) {$\i$};}}
\draw[decorate,decoration={brace,amplitude=5pt},line width=.57pt]
  (105,5)--(105,-59);
\node[font=\large] at (129,-27) {$\longmapsto$};
\foreach \y/\lab/\outside/\inside/\val in {
   0/G/webred/webblue/+,-42/K/webblue/webred/-}{
  \node[anchor=east] at (191,\y) {$\lab(P,Q)$};
  \foreach \i in {0,1,2}{
    \ifnum\i=1 \def\clr{\inside}\else \def\clr{\outside}\fi
    \ifnum\y=0
       \draw[wmCmp,\clr] (208+30*\i,\y)--(238+30*\i,\y);
    \else
       \draw[wmCmp,\clr] (238+30*\i,\y)--(208+30*\i,\y);
    \fi}
  \foreach \i in {1,2,3,4}{
    \node[wmDot] at (178+30*\i,\y) {}
      node[below=3pt] at (178+30*\i,\y) {$\i$};}
  \node[anchor=west] at (318,\y) {$\omega(\lab)=\val\tfrac14$};}
\end{tikzpicture}
\caption{\label{fig:twographs}Going from $G$ to $K$ reverses every arrow and interchanges red and blue.}
\end{figure}

We write $G=G(P,Q)$ and $K=K(P,Q)$. The two graphs have opposite arrows and opposite colors (Fig.~\ref{fig:twographs}), and ordered-partition reciprocity gives $\mathsf P_x(K)=(-1)^n \mathsf P_{-x}(G)$, also on every induced subset. To see this, we sort ties in a linear extension of $P$ for $K$ and in the reverse order for $G$. Descents and ascents then change places in the two binomial counts. Thus $F_xD_v$ evaluates $H(x;G,v)$, and $R(P,Q)=(-1)^{n+1}\omega(G)$ on connected inputs. Setting $x=1$ gives the second formula.

The coefficient $H_\omega(G;v)$ is the response to an observable inserted at $v$~\cite{causal}. The marked matrix thus collects the responses for all time orders and all colorings that the diagrams of the web allow. A cyclic source has no time order, and we have to go back to the formal graph $K$.

The replica number $x$ acts as a power of the evolution. The term linear in $x$ differentiates the logarithm, and gives the weight up to its sign, whatever the mark. At $x=1$ we have a single evolution, and find the response. For one red arrow $1\to2$ this reads
\begin{equation}
 H(x;G,1)=\tfrac12(x-x^2),\qquad H(x;G,2)=\tfrac12(x+x^2).
\end{equation}
Both begin with the same weight, and only the second is still there at $x=1$.

We can also read the unique-sink rule~\cite{causal} from the matrix. For an acyclic source, Eq.~\eqref{eq:m3} factors over the outgoing stars. A nonzero entry requires a unique sink at $v$ and a single color at every other outgoing star. Reversing the target exchanges the colors at each of these $n-1$ stars, and we find
\begin{equation}
 D_v(P,Q)=(-1)^{n-1}D_v(P,\operatorname{rev}Q).
\end{equation}
Here we read $D_v$ on all orientations of the comparison graph, since the reversed target need not be a diagram of the web. For the target $B1B$ the reversed arrows would put the second end of $B$ before the first. For a directed cycle $P$ of three or more pieces we have $D_v(P,P)=1$ and $D_v(P,\operatorname{rev}P)=0$, so the source has to be acyclic.

\section{Examples}\label{sec:examples}
So far we have hardly touched the color. We now evaluate it in two webs. We compare the number of independent rows with the number of independent colors,
\begin{equation}\label{eq:ranks}
 \mt=\rk R,\qquad \rcol=\dim\Span\{\tC(P)\}_P ,
\end{equation}
with all external indices open. By Eq.~\eqref{eq:common} the colors of $R$ are the colors of the marked rows, and by Theorem~\ref{res:root} we find $\mt$ from reachability. As long as the gluons other than $b$ have no directed cycle among themselves, we show in Appendix~\ref{app:row} that
\begin{equation}\label{eq:row}
 D_b(P,:)=\prod_{u\ne b}(1-\tau_u)\,P ,
\end{equation}
where $\tau_u$ reverses all arrows that leave $u$ in the original $P$, simultaneously for the chosen vertices.
If these arrows lie on a single line, the two choices place the color matrix of $u$ on either side of what comes after it, and this gives a commutator. If they lie on two lines, $u$ makes the same choice on both, as in Eq.~\eqref{eq:switch}.

\subsection{A four-loop web with a returning gluon}\label{sub:star}
Let one gluon $B$ return to its own line $h$ and let the other gluons connect $h$ to pairwise distinct other lines. Its two ends carry the matrices $T_a$ and $T^a$ with the index $a$ summed.
If we mark $B$, an exchange between the two ends is earlier than the second end only and gives a commutator with $T^a$. An exchange before both of them gives a commutator with their product.

If the word on $h$ is $uBwB$, the color of the marked row is thus
\begin{equation}\label{eq:words}
 \ad_uQ(w),\qquad Q(w)=\sum_aT_a\ad_wT^a,\qquad \ad_w=\ad_{X_{i_1}}\cdots\ad_{X_{i_j}},\quad w=i_1\cdots i_j ,
\end{equation}
where $X_i$ is the color matrix of exchange $i$ on $h$. We leave the generators on the other lines understood. Exchanges behind the second end do not lead to $B$, and the row vanishes.

In the smallest case a single exchange 1 stands next to $B$. The rows for $B1B$ and $1BB$ do not vanish. Their colors are
\begin{equation}\label{eq:small}
 \sum_aT_a[X,T^a]=-\tfrac12C_AX,\qquad [X,C_h]=0 ,
\end{equation}
where $C_A$ and $C_h$ are the Casimir operators of the adjoint representation and of the line $h$. The second row is allowed by causality and yet it has no color, because the two ends of $B$ combine into a matrix that commutes with everything.

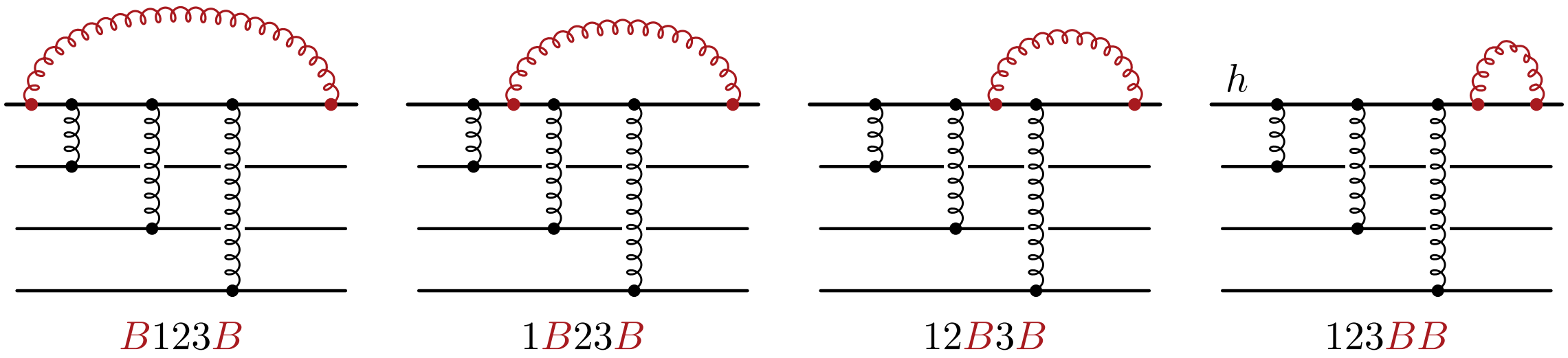
\begin{figure}[!t]
\centering
\begin{tikzpicture}[
    x=1pt,y=1pt,inner sep=0pt,outer sep=0pt,
    font=\normalsize,line cap=round,line join=round,
    rail/.style={line width=.86pt},
    exchange/.style={line width=.55pt,decorate,
      decoration={coil,amplitude=1.945pt,segment length=#1pt,aspect=.75}},
    return gluon/.style={draw=rbred,line width=.60pt,decorate,
      decoration={coil,amplitude=1.995pt,segment length=\pitch pt,aspect=.75}}]
  \foreach \panel/\startB/\rise/\pitch/\word in {%
       0/7/24.6/4.17/{\textcolor{rbred}{B}123\textcolor{rbred}{B}},
       1/29/21.1/4.23/{1\textcolor{rbred}{B}23\textcolor{rbred}{B}},
       2/51/18.3/4.13/{12\textcolor{rbred}{B}3\textcolor{rbred}{B}},
       3/73/14.8/3.94/{123\textcolor{rbred}{B}\textcolor{rbred}{B}}}{
    \begin{scope}[shift={(\panel*110,0)}]
      \draw[rail,line width=1.01pt] (0,0)--(96,0);
      \ifnum\panel=3 \node[above=3.5pt] at (7,0) {$h$};\fi
      \foreach \y in {-17,-34,-51} \draw[rail] (3,\y)--(93,\y);
      \foreach \x/\y in {40/-17,62/-17,62/-34}
        \fill[white] (\x-3.25,\y-1.5) rectangle (\x+3.25,\y+1.5);
      \foreach \x/\y/\step in {18/-17/3.88,40/-34/4.09,62/-51/4.14}{
        \draw[exchange=\step] (\x,0)--(\x,\y);
        \fill (\x,0) circle (1.7pt) (\x,\y) circle (1.7pt);
      }
      \draw[return gluon] (\startB,0)
        .. controls (\startB,{4*\rise/3}) and (89,{4*\rise/3}) .. (89,0);
      \foreach \x in {\startB,89} \fill[rbred] (\x,0) circle (1.75pt);
      \node[anchor=base] at (48,-67) {$\word$};
    \end{scope}
  }
\end{tikzpicture}
\caption{\label{fig:star}The first end of $B$ moves along $h$. We read the attachments from left to right.}
\end{figure}

In Fig.~\ref{fig:star} three gluons connect $h$ to three other lines and $B$ returns to $h$. This web has 60 diagrams. The three gluons meet $B$ only on $h$, so causality requires the second end of $B$ to come last. With six orders of the gluons and four places for the first end of $B$ we find 24 rows, in agreement with the rank in Ref.~\cite{agar24}, Eqs.~(15)--(17) and~(C16)--(C17).

\begin{figure}[!ht]
\centering
\begin{tikzpicture}[qdiagram]
 \foreach \x/\e/\lab in {0/-38/{\textcolor{rbblue}{X}\textcolor{rbred}{B}w\textcolor{rbred}{B}},124/-15/{\textcolor{rbred}{B}\textcolor{rbblue}{X}w\textcolor{rbred}{B}},248/15/{\textcolor{rbred}{B}w\textcolor{rbblue}{X}\textcolor{rbred}{B}}}{
 \begin{scope}[xshift=\x pt]
  \draw[wilson] (-47,0)--(47,0) (-47,-23)--(47,-23);
  \backgluon{-27}{27}{0}{21}
  \draw[gluon,rbblue] (\e,0)--(\e,-23);
  \gdot{rbblue}{\e,0}\gdot{rbblue}{\e,-23}
  \fill[white] (-7.5,-2) rectangle (7.5,2);
  \node at (0,0) {$\cdots$};
  \node at (0,-37) {$\lab$};
 \end{scope}}
 \node at (62,-8) {$=$};\node at (186,-8) {$-$};
\end{tikzpicture}
\caption{\label{fig:move}The marked color of $XBwB$ as the difference of the two colors with $X$ inside $B$.}
\end{figure}
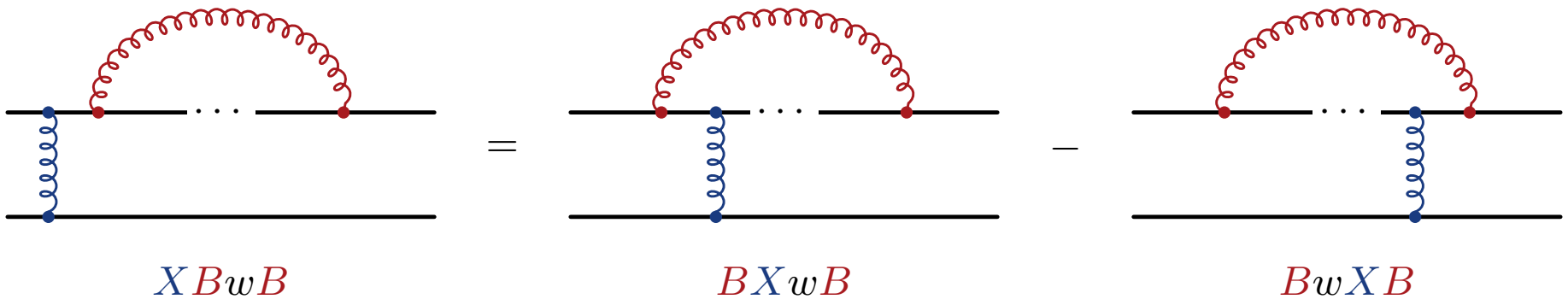

To compare their colors we pick up a gluon $X$ just before the first end. The sum over $a$ is invariant under color rotations, so we can trade a commutator at the first end for one at the second,
\begin{equation}
 \sum_a[X,T_a]\ad_wT^a=-\sum_aT_a\ad_w[X,T^a] .
\end{equation}
Adding the commutator with the rest of the color, we find
\begin{equation}\label{eq:move}
 [X,Q(w)]=Q(Xw)-Q(wX).
\end{equation}
The gluon enters at either end of the word (Fig.~\ref{fig:move}). With nothing else inside, the two terms are equal and we recover the second zero of Eq.~\eqref{eq:small}.

\begin{table}[!b]
\centering
\begin{tabular}{@{}clclc@{}}
\toprule
Inside $B$ & Diagram & Rows & Color of the row & Colors so far\\
\midrule
0 & $ijkBB$&6&$0$&0\\
1 & $ijBkB$&6&$Q(ijk)-Q(ikj)-Q(jki)+Q(kji)$&2\\
2 & $iBjkB$&6&$Q(ijk)-Q(jki)$&4\\
3 & $BijkB$&6&$Q(ijk)$&6\\
\bottomrule
\end{tabular}
\caption{\label{tab:4}Marked rows of the four-loop web on a fundamental $\SU(3)$ line. The letters $i,j,k$ are distinct.}
\end{table}

We repeat this until nothing is left outside, and obtain Table~\ref{tab:4}.
The colors of all 24 marked rows are combinations of the colors of the last six.
For a fundamental $\SU(3)$ line $h$ these are independent (Appendix~\ref{app:local}), and hence
\begin{equation}\label{eq:counts}
 \underbrace{60}_{\text{diagrams}}\ \longrightarrow\ \underbrace{24}_{\text{causality}}\ \longrightarrow\ \underbrace{6}_{\text{color}} .
\end{equation}
The first step only uses the arrows. The second uses the invariance of the color sum in $B$ and holds for any group. That the last number is exactly six depends on the representation.
For a fundamental $\SU(2)$ line it is four. Indeed, for traceless $2\times2$ matrices we have $XY+YX=\tr(XY)\1$, with $\1$ the identity matrix. The formula in Appendix~\ref{app:local} then gives
\begin{equation}
Q(XYZ)=-2\tr(XY)Z-2\tr(YZ)X+2\tr(XYZ)\1 .
\end{equation}
Adding a word and its reverse gives, up to a common factor, a sum of two of the three pairings $\tr(XY)Z$, $\tr(YZ)X$ and $\tr(ZX)Y$. The three such sums span all three pairings. We separate them by taking two equal Pauli matrices and a third orthogonal to them. Subtracting the reverse gives $4\tr(XYZ)\1$, which is nonzero for three distinct Pauli matrices.
That is all there is room for, since there are only four independent invariants with three adjoint indices and the two indices of $h$. For $\SU(3)$ there are ten, and we reach six.

\subsection{A cycle of exchanges}\label{sub:ring}
Let $m\ge3$ fundamental $\SU(N)$ lines form a cycle with one gluon between each pair of neighbors and no returning gluon. On line $i$ let $X$ and $Y$ be the color matrices of the incoming and the outgoing gluon for a fixed direction around the cycle. The two orders are $S_i\pm\tfrac12F_i$ with
\begin{equation}\label{eq:FS}
 F_i=[X,Y],\qquad S_i=\tfrac12\{X,Y\} .
\end{equation}

\begin{figure}[!ht]
\centering
\begin{tikzpicture}[qdiagram]
 \foreach \x/\p in {0/0,190/1}{
 \begin{scope}[xshift=\x pt]
  \draw[wilson,midwayarrow] (-33,-26)--(-33,26);
  \draw[wilson,midwayarrow] (29,-30)--(-29,-30);
  \ifnum\p=0
   \draw[wilson,midwayarrow] (29,30)--(-29,30);\draw[wilson,midwayarrow] (33,-26)--(33,26);
  \else
   \draw[wilson,midwayarrow] (-29,30)--(29,30);\draw[wilson,midwayarrow] (33,26)--(33,-26);
  \fi
  \ifnum\p=0 \colorlet{sw}{rbblue}\else\colorlet{sw}{black}\fi
  \foreach \sx/\sy/\clr in {-1/1/rbred,1/1/black,1/-1/sw,-1/-1/black}{
   \begin{scope}[xscale=\sx,yscale=\sy]
    \draw[gluon,\clr] (13.5,30) .. controls (13.5,18) and (22,12) .. (33,12);
    \gdot{\clr}{13.5,30}\gdot{\clr}{33,12}
   \end{scope}}
  \node[rbred] at (-12,11) {$b$};
  \node at (49,0) {$\longrightarrow$};
  \begin{scope}[xshift=99pt]
   \vdotat{b}{-23,22}\vdotat{r}{23,22}\vdotat{l}{-23,-22}\vdotat{q}{23,-22}
   \gdot{rbred}{b}\vat{b}{above=1pt}{\textcolor{rbred}{b}}
   \matedge{l}{b}
   \ifnum\p=0
    \gdot{rbblue}{q}\matedge{r}{b}\matedge{q}{r}\matedge{q}{l}
    \node at (0,29) {$F$};\node at (31,0) {$j$};\node at (0,-30) {$i$};
   \else
    \matedge{b}{r}\matedge{r}{q}\matedge{q}{l}
    \node at (0,29) {$i$};\node at (31,0) {$F$};\node at (0,-30) {$F$};
   \fi
   \node at (-31,0) {$F$};
  \end{scope}
  \node at (49,-48) {(\ifnum\p=0 a\else b\fi)\ \ \ifnum\p=0 switch\else cycle\fi};
 \end{scope}}
\end{tikzpicture}
\caption{\label{fig:switch}Two orders on the square, each with its graph of arrows. We draw the marked gluon $b$ in red and the switch in blue.}
\end{figure}
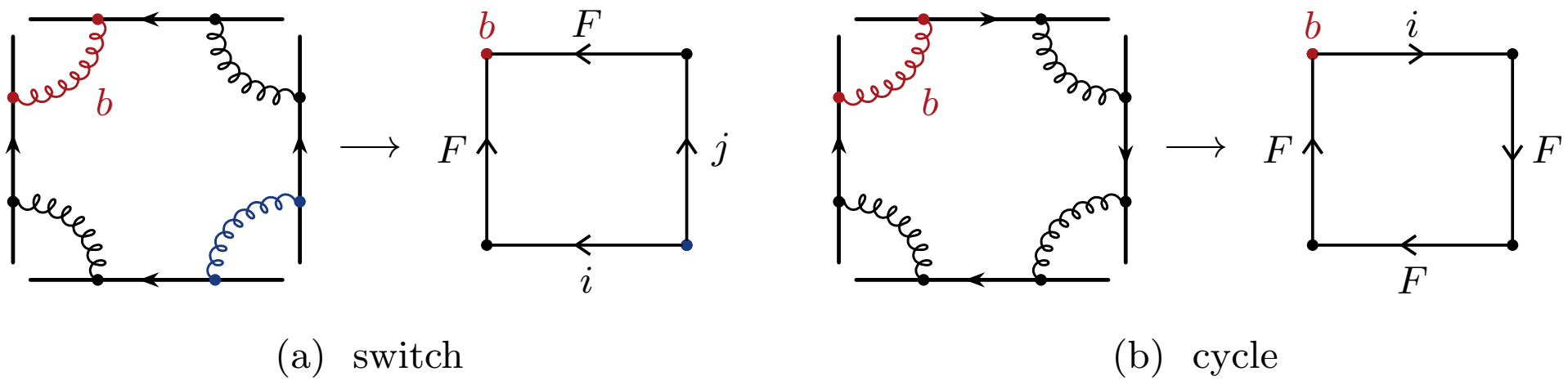

We mark one gluon $b$. The others form a path whose two ends meet $b$, and each of them must lead to $b$. If the arrows run all the way round, they do, and this gives two rows. Otherwise the arrows on the path have to point away from a single gluon in both directions. Any of the $m-1$ other gluons can play this part, and we call it the \emph{switch} (Fig.~\ref{fig:switch}). In total
\begin{equation}\label{eq:ringrows}
 \mt=m+1 .
\end{equation}

In a row with a switch, no arrow leaves the mark $b$. Every gluon other than $b$ and the switch has one outgoing arrow and gives a commutator $F$ on that line. The switch has two outgoing arrows, on lines $i$ and $j$. It makes a single choice for both, and we find
\begin{equation}\label{eq:switch}
 \left(S_i-\tfrac12F_i\right)\left(S_j+\tfrac12F_j\right)-\left(S_i+\tfrac12F_i\right)\left(S_j-\tfrac12F_j\right)=S_iF_j-F_iS_j .
\end{equation}
Where the matrix gives a commutator on one line, it gives an anticommutator on the other.

Let $U_i$ be the tensor with $S$ on line $i$ and $F$ on all others, with the adjoint indices contracted around the cycle, and let $U_*$ have $F$ on every line. Up to a sign the rows with a switch have the colors
\begin{equation}\label{eq:diff}
 U_i-U_j .
\end{equation}
In the other two rows every gluon except $b$ gives a commutator. Only the line on which $b$ comes first keeps its order. If this is line $i$, the color is, up to a sign,
\begin{equation}\label{eq:around}
 U_i\pm\tfrac12U_* ,
\end{equation}
with one sign for each direction.

For every $m\ge3$ and $N\ge2$ all these colors are independent,
\begin{equation}\label{eq:ringcolor}
 \rcol=m+1=\mt .
\end{equation}

To see this, we test one line at a time. If we close the external indices of line $i$, every tensor with a commutator on this line vanishes and only $U_i$ is left. Contracting its other lines with traceless matrices $Z_1,\ldots,Z_{m-1}$, we obtain a nonzero multiple of $\Tr(\ad_{Z_1}\cdots\ad_{Z_{m-1}})$ in the adjoint representation.
We may work in $\mathfrak{sl}_N(\mathbb C)$. For even length $k$ take every $Z_i$ equal to $H=\mathrm{diag}(1,-1,0,\ldots,0)$. With diagonal entries $h_a$ the trace is $\sum_{a,b}(h_a-h_b)^k>0$. For odd $k\ge3$ take the difference of the two orders of $E_{12},E_{21}$ followed by $k-2$ copies of $H$. Their bracket is $H$, giving the preceding even trace at length $k-1$. Each $U_i$ is thus separated from the rest, and $U_*$ is nonzero by the same test at length $m$. The $m-1$ differences of Eq.~\eqref{eq:diff} connect all the lines, so they span the hyperplane of differences among the $U_i$. Modulo these differences the two colors of Eq.~\eqref{eq:around} have coordinates $(1,1/2)$ and $(1,-1/2)$ in the common class of the $U_i$ and the class of $U_*$, up to overall signs.

In the four-loop web
the color rank for $\SU(3)$ is a quarter of the mixing rank. On the cycle the two ranks agree.
\subsection{A column in gravity}\label{sub:gravity}

The first two examples use the rows of $R$. To see a column at work we turn to gravity. The logarithm $N=-\ii\log S$ of the scattering operator of two masses is again a sum over orders of events~\cite{Damgaard,eikonal}, and the weights are again entries of a mixing matrix. In $D=4-2\epsilon$ dimensions these orders can bring infrared poles.
We first identify a cancellation at third order in Newton's constant $G$. We then compute a restricted column sum and state the physical assumptions needed to use it.

We take the integrals and the phases from the literature and ask which words are allowed. An entry $R(P,Q)$ involves two of them. The source $P$ tells us the order of the events in time. The target $Q$ tells us the order in which they act.

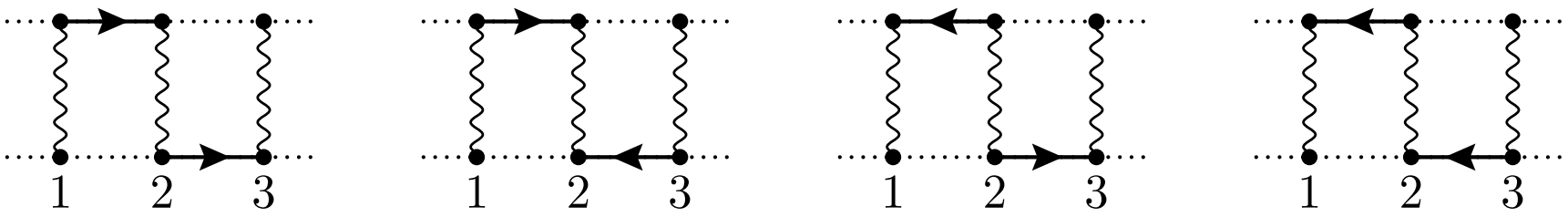
\begin{figure}[!ht]
\centering
\begin{tikzpicture}[web]
\foreach \X/\topdir/\botdir/\word/\s/\r in {0/1/1/{123}/1/{1/3},86/1/-1/{132,\ 312}/2/{-1/6},172/-1/1/{213,\ 231}/2/{-1/6},258/-1/-1/{321}/1/{1/3}}{
 \begin{scope}[shift={(\X,0)}]
 \foreach \Y in {0,-28}{\draw[line width=.8pt,dash pattern=on .01pt off 2.4pt] (-32,\Y)--(32,\Y);}
 \draw[line width=.8pt] (-21,0)--(0,0) (0,-28)--(21,-28);
 \foreach \x/\j in {-21/1,0/2,21/3}{\draw[graviton] (\x,-28)--(\x,0);\webdot{\x,0}\webdot{\x,-28}\node[below=2.6pt] at (\x,-28) {$\j$};}
 \foreach \x/\Y/\d in {-10.5/0/\topdir,10.5/-28/\botdir}{\fill[shift={(\x,\Y)},xscale=\d] (3.6,0)--(-2.8,2.8)--(-1.7,0)--(-2.8,-2.8)--cycle;}
 \node[anchor=base] at (0,-54) {$\word$};
 \node[anchor=base] at (0,-73) {$\s$};\node[anchor=base] at (0,-87) {$\r$};
 \end{scope}}
\draw[line width=.32pt] (-86,-60.5)--(290,-60.5);
\node[anchor=base west] at (-86,-54) {words};\node[anchor=base west] at (-86,-73) {$s(P)$};\node[anchor=base west] at (-86,-87) {$R(P,Q)$};
\end{tikzpicture}
\caption{\label{fig:threegravitons}The four sources $P$ of three gravitons. Each mass compares only the two gravitons joined by a solid line. The arrow points to the later one.}
\end{figure}

At order $G^3$ the masses exchange three gravitons, with the comparisons of Fig.~\ref{fig:four}. In the integral that depends on the time order, each mass compares the middle graviton with one of the outer ones~\cite{eikonal}. The arrow points to the later one, and the two arrows are the source $P$. Nothing forbids a word here, and the six words fall into four sources (Fig.~\ref{fig:threegravitons}).

Let the target $Q$ be the first of the four diagrams. In Ref.~\cite[Eqs.~(5.12) and~(5.13)]{eikonal} the two chains together have weight $2/3$ and the two forks $1/3$, with double poles in the ratio $1/2$ to $-1$. The minus sign comes from the propagators. Once we count it with $R$, the double pole of a diagram is proportional to its number of words $s(P)$. We multiply the last two rows of the figure and add them up,
\begin{equation}\label{eq:gravzero}
 \sum_P s(P)R(P,Q)=\frac13-2\cdot\frac16-2\cdot\frac16+\frac13=0 .
\end{equation}
This is how the double pole of the eikonal cancels in Ref.~\cite{eikonal}.

To model the order-$G^4$ term we keep a vacuum and a one-graviton sector. Write $E$ for emission and $A$ for absorption. Assume that the soft insertion $X$ acts diagonally with the relative phase of the excited state after removal of a common vacuum phase. In action order only $EXA$ then survives. This effective description requires matching, since the Coulomb operator of Ref.~\cite{gms} acts also on the massive particles.

The source can still be any of the six words. All three pieces lie on one time axis, so the weight depends only on the number of neighbors in the target that stand in the opposite order in the source. By Eq.~\eqref{eq:special} the weights are $1/3$, $-1/6$ and $1/3$ for zero, one and two such pairs. Each reversed pair brings a sign, and this is why the weights alternate. For $XEA$, $EXA$ and $EAX$ we find $-1/6$, $1/3$ and $-1/6$. The three words with $A$ before $E$ repeat these numbers, and the whole column gives zero.

\begin{figure}[!ht]
\centering
\begin{tikzpicture}[web]
\foreach \X/\x/\word/\r/\s in {0/-27/XEA/{-1/6}/yes,112/0/EXA/{1/3}/no,224/27/EAX/{-1/6}/yes}{
 \begin{scope}[shift={(\X,0)}]
 \foreach \Y in {0,-28}{\draw[rail] (-41,\Y)--(41,\Y);}
 \draw[graviton,hardviolet,line width=.7pt] (-13,-28)--(13,0);
 \ifnum\X=112 \draw[white,line width=5pt] (0,-18.5)--(0,-9.5);\fi
 \draw[graviton] (\x,-28)--(\x,0);
 \webdot{\x,-28}\webdot{\x,0}\foreach \q in {(-13,-28),(13,0)}{\node[piecept,fill=hardviolet] at \q {};}
 \node[below=2.6pt] at (-13,-28) {$E$};\node[above=2.6pt] at (13,0) {$A$};
 \node[below=2.6pt] at (\x,-28) {$X$};
 \node at (0,-51) {$\word$};
 \node at (0,-70) {$\r$};\node at (0,-84) {\s};
 \end{scope}}
\draw[line width=.32pt] (-104,-60.5)--(265,-60.5);
\node[anchor=west] at (-104,-70) {$R$};\node[anchor=west] at (-104,-84) {outside};
\end{tikzpicture}
\caption{\label{fig:flight}A soft exchange (black) before, during and after the flight of the graviton (teal). Each of $E$ and $A$ is a single event of order $G^{3/2}$, and $X$ is of order $G$.}
\end{figure}

We assume that the leading soft contribution considered here comes from factors at the two ends of the hard evolution, as motivated at fourth order by Ref.~\cite[Eq.~(62)]{gms}. For $E$ before $A$ this selects $XEA$ and $EAX$, each with weight $-1/6$, and excludes $EXA$ (Fig.~\ref{fig:flight}). A finite flight at fixed emission and absorption times alone would not prove this after integration.

We would now like to know what happens with more exchanges. The same argument leaves the targets that begin with $E$, end with $A$ and have $X_1,\ldots,X_p$ in between. We first look at the whole column of $Q_p=EX_1\cdots X_pA$ and collect the sources by the place of $A$,
\begin{equation}\label{eq:gravW}
 W_{p,j}=\sum_{P:\,j\text{ before }A}R(P,Q_p),\qquad 0\le j\le p+1 .
\end{equation}
Suppose that a piece $Y$ comes right before $A$ in the source and that the two change places. If $Y$ and $A$ sit on different levels, the sort does not notice. If they share a level they stay side by side, and we can reach $Q_p$ only from the order $X_pA$. We can then delete $X_p$ and are left with a sort for $Q_{p-1}$. This gives
\begin{equation}\label{eq:gravswap}
 W_{p,j}-W_{p,j-1}=W_{p-1,j-1} .
\end{equation}
Each row in Table~\ref{tab:triangle} thus follows from the row above it, up to one number that we can add to the whole row. This is where we need $s^{\mathsf T}R=0$ of Theorem~\ref{res:column}. Each word has $s=1$, so the row has to add up to zero, and the number is fixed.

\begin{table}[!ht]
\centering
\renewcommand{\arraystretch}{1.15}
\begin{tabular}{@{}crrrrrc@{}}
\toprule
$p$ & $j=0$ & 1 & 2 & 3 & 4 & sum\\
\midrule
0 & $\mathbf{-1/2}$ & $1/2$ & & & & 0\\
1 & $\mathbf{1/6}$ & $-1/3$ & $1/6$ & & & 0\\
2 & $\mathbf{0}$ & $1/6$ & $-1/6$ & $0$ & & 0\\
3 & $\mathbf{-1/30}$ & $-1/30$ & $2/15$ & $-1/30$ & $-1/30$ & 0\\
\bottomrule
\end{tabular}
\caption{\label{tab:triangle}The column $W_{p,j}$. The differences in a row give the row above.}
\end{table}

To see which numbers come out, let $w_{p+1}=W_{p,0}$ be the first entry of the row and set $w_0=1$. Without an exchange we have $W_{0,1}-W_{0,0}=1$. Solving Eq.~\eqref{eq:gravswap} and adding up the row, we are left with
\begin{equation}\label{eq:gravbern}
 W_{p,j}=\sum_{a=0}^{j}\binom ja\,w_{p+1-a},\qquad
 \sum_{k=0}^{p+1}\binom{p+2}{k}\,w_k=0 .
\end{equation}
The second equation is the recursion that defines the Bernoulli numbers, and $w_k=B_k$ with $B_1=-1/2$. The Bernoulli numbers thus come with the column rule, and we need not put them in.

For the endpoint contribution we allow only the words with every exchange outside the flight. The phases commute, so we add up the orders $\sigma$ of the exchanges in the target. Let $C_{p,r}$ be this sum for a source with $E$ before $A$ and $r$ exchanges in flight,\begin{equation}
 C_{p,r}=\sum_{\sigma\in S_p}R(P,EX_\sigma A) .
\end{equation}
Move an exchange just outside the flight to the inside, past $E$ on the left or past $A$ on the right. The sort notices the change only on a tie. On the left the tied pair must now be $EX_i$, at the beginning of the target. Delete $X_i$ from the block of $E$. Conversely, in every shorter sort insert $X_i$ just after $E$ on that level. The number of occupied levels stays the same, and so does the weight. On the right we do the same with $X_iA$. By induction on $p$, when the number inside goes from $r-1$ to $r$, the increase is $C_{p-1,r-1}$. Moving all the exchanges inside shows that the initial sum depends only on $r$, since with all of them inside the sources differ only by relabeling.

Starting with $C_{0,0}=1/2$, we now have $C_{p,r}-C_{p,r-1}=C_{p-1,r-1}$. By Eq.~\eqref{eq:gravswap} and induction, $C_{p,r}+W_{p,r}$ is constant in $r$. Put all outside exchanges before $E$. On relabeling the targets as $Q_p$, the sources for all $r$ and all permutations run once through the words ending in $A$. Hence $\sum_{r=0}^p C_{p,r}=W_{p,p+1}$. The $p+1$ equal quantities therefore add up to the sum of the whole row of $W$, which is zero. We conclude that
\begin{equation}\label{eq:gravend}
 C_{p,r}=-W_{p,r},\qquad C_{p,0}=-B_{p+1} .
\end{equation}
The whole row sums to zero. The endpoint model uses its edge. Reversing the entire source complements the descent number in Eq.~\eqref{eq:special}, giving a factor $(-1)^{p+1}$. For odd $p$ this is one. For even $p\ge2$ the edge vanishes. At $p=0$ the two orders have opposite weights.

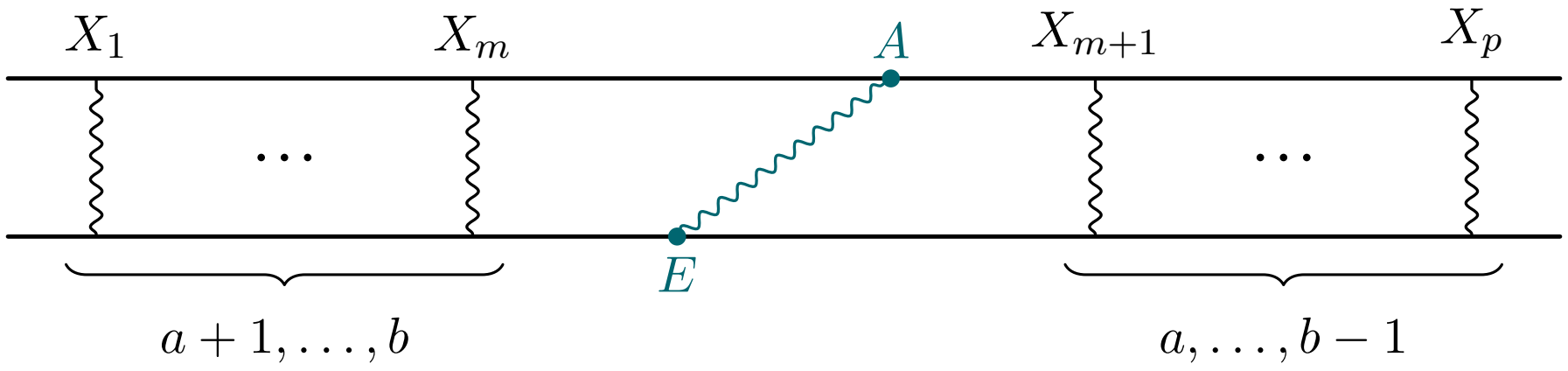
\begin{figure}[!ht]
\centering
\begin{tikzpicture}[web19]
\draw[line width=.92pt] (-167,17)--(167,17) (-167,-17)--(167,-17);
\foreach \x/\word in {-148/1,-67/m,67/{m+1},148/p}{
 \draw[graviton,black,line width=.62pt] (\x,-17)--(\x,17);
 \node[above=3.1pt] at (\x,17) {$X_{\word}$};}
\foreach \x in {-107.5,107.5}
  \foreach \d in {-5,0,5}\fill (\x+\d,0) circle (.81pt);
\draw[graviton,hardviolet,line width=.62pt] (-23,-17)--(23,17);
\fill[hardviolet] (-23,-17) circle (1.93pt) (23,17) circle (1.93pt);
\node[below=3.1pt,hardviolet] at (-23,-17) {$E$};
\node[above=3.1pt,hardviolet] at (23,17) {$A$};
\foreach \x/\levels in {-107.5/{a+1,\ldots,b},107.5/{a,\ldots,b-1}}{
 \draw[line width=.58pt,decorate,decoration={brace,mirror,amplitude=4.4pt}]
      (\x-47,-23)--(\x+47,-23);
 \node[wmBase] at (\x,-42) {$\levels$};}
\end{tikzpicture}
\caption{\label{fig:levels}With $E$ on level $a$ and $A$ on level $b$, each exchange has $d=b-a$ choices.}
\end{figure}

We can get the same number directly from the definition of $R$, without using the column rule. Take $r=0$ and let $A$ sit $d$ levels above $E$. An exchange before $E$ must move up and one after $A$ must move down. Either one has $d$ choices (Fig.~\ref{fig:levels}). Each assignment fixes just one order of the exchanges in the target. With $0^0=1$ we find
\begin{equation}\label{eq:gravcount}
 \sum_{\sigma\in S_p}F_x(P,EX_\sigma A)=\sum_{d=0}^{x-1}(x-d)\,d^{\,p}=x\sum_{d=0}^{x-1}d^{\,p}-\sum_{d=0}^{x-1}d^{\,p+1} .
\end{equation}
The first term on the right has no part linear in $x$. In the second term the linear part is $-B_{p+1}$ by the formula for sums of powers.

\begin{figure}[!b]
\centering
\begin{tikzpicture}[web]
\foreach \X/\Y/\e/\a/\u/\v/\word/\eq in {
 0/0/2/3/0/1/{XYEA}/{-\frac1{12}+\frac1{12}=0},112/0/1/2/0/3/{XEAY}/{\frac1{12}-\frac1{12}=0},224/0/0/1/2/3/{EAXY}/{-\frac1{12}+\frac1{12}=0},
 0/-86/0/2/1/3/{EXAY}/{-\frac1{12}-\frac1{12}=-\frac16},112/-86/1/3/0/2/{XEYA}/{-\frac1{12}-\frac1{12}=-\frac16},224/-86/0/3/1/2/{EXYA}/{\frac14-\frac1{12}=\frac16}}{
 \begin{scope}[shift={(\X,\Y)}]
 \foreach \y in {0,-24}{\draw[rail] (-41,\y)--(41,\y);}
 \pgfmathsetmacro{\xe}{-28+18*\e}\pgfmathsetmacro{\xa}{-28+18*\a}
 \draw[graviton,hardviolet,line width=.7pt] (\xe,-24)--(\xa,0);
 \foreach \s in {\u,\v}{\pgfmathsetmacro{\xx}{-28+18*\s}
  \pgfmathtruncatemacro{\inside}{(\s>\e)*(\s<\a)}
  \ifnum\inside=1 \pgfmathsetmacro{\yy}{-24+24*(\s-\e)/(\a-\e)}\draw[white,line width=4.6pt] (\xx,{\yy-3.6})--(\xx,{\yy+3.6});\fi
  \draw[graviton] (\xx,-24)--(\xx,0);\webdot{\xx,0}\webdot{\xx,-24}}
 \node[piecept,fill=hardviolet] at (\xe,-24) {};\node[piecept,fill=hardviolet] at (\xa,0) {};
 \node at (0,-36) {$\word$};
 \node at (0,-53) {$\eq$};
 \end{scope}}
\node[anchor=west] at (-120,-12) {outside};\node[anchor=west] at (-120,-98) {inside};
\end{tikzpicture}
\caption{\label{fig:twox}The weights of $EXYA$ and $EYXA$ for two exchanges, and their sum.}
\end{figure}
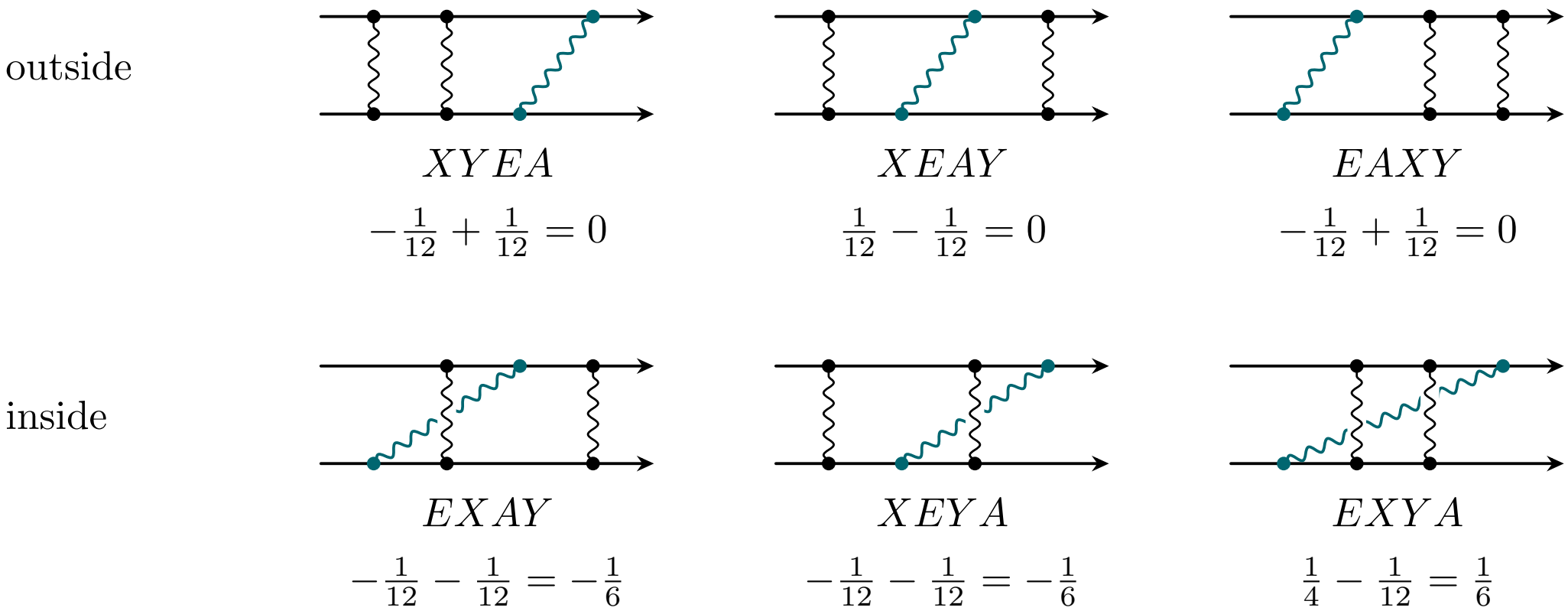

Figure~\ref{fig:twox} shows how the zero comes about for two exchanges. In an allowed word the two targets always differ by one reversed pair, so their weights have opposite signs. Here they also have the same size, and nothing is left. With an exchange in flight something is left, but the endpoint model omits it.

Take $p\ge1$. As in Ref.~\cite{gms}, we display the coefficients in $G$, writing $N=\sum_{n\ge1}G^n N^{(n)}$ for the vacuum Magnusian. We strip $G^{3/2}$ from the leading emission amplitude $h_k$ and $G$ from each soft phase. Assume a single hard emission and absorption, with squared amplitude $|h_k|^2$ summed over modes and polarizations, and commuting relative phases $\Delta_{k,L},\Delta_{k,R}$ at the two ends. Assume no other term contributes at this pole order in the sector considered. Put $\Delta_k=\Delta_{k,L}+\Delta_{k,R}$. Summing the ordered factors $\Delta_{k,L}^j\Delta_{k,R}^{p-j}/(j!(p-j)!)$ gives $\Delta_k^p/p!$. The two hard orders each have factor $1/2$ in the quadratic hard exponential. Their weights agree for odd $p$ and both vanish for even $p$. With $\ii$ per piece and $-\ii$ from $N$ we obtain
\begin{equation}\label{eq:gravphase}
N_{\rm end}^{(p+3)}\ \supset\ (-\ii)\,\ii^{p+2}\,C_{p,0}\sum_k|h_k|^2\,\frac{\Delta_k^p}{p!},\qquad
 \Delta_k=\frac{\xi\,\omega_k}{\epsilon}+\cdots .
\end{equation}
Write $E_{\rm cm}^2=m_1^2+m_2^2+2m_1m_2\gamma$ and $F(\gamma)=(2\gamma^2-1)/\sqrt{\gamma^2-1}$ for the relative Lorentz factor $\gamma>1$. In the incoming center-of-mass frame $\omega_k=k\cdot(p_1+p_2)/E_{\rm cm}$, where $p_1$ and $p_2$ are the incoming momenta, and $E_{\rm rad}^{(3)}=\sum_k\omega_k|h_k|^2$ includes the on-shell measure and polarization sum. The commutator of the emission with the Coulomb operator gives $F'(\gamma)$ for every mode~\cite[Eq.~(69)]{gms}, and the tail gives $-2$~\cite[Eq.~(70)]{gms}. We thus find $\xi=E_{\rm cm}(F'(\gamma)-2)$, in agreement with the integrated pole in Eq.~(72) there. The extension to repeated insertions is an assumption. Provided the moment exists and the pole can be extracted under the integral, the endpoint contribution to $N^{(p+3)}$ at pole order $p$ is

\begin{equation}\label{eq:gravpole}
b_p\left(\frac{\xi}{\epsilon}\right)^{\!p}\int_0^\infty\!\dd\omega\,\omega^{p-1}\,\frac{\dd E_{\rm rad}^{(3)}}{\dd\omega},\qquad
 b_p=\frac{(-\ii)\,\ii^{p+2}}{p!}\,(-B_{p+1}) .
\end{equation}

The first coefficients are
\begin{equation}\label{eq:gravb}
 b_1=\frac16,\qquad b_2=0,\qquad b_3=\frac1{180},\qquad b_4=0,\qquad b_5=\frac1{5040} .
\end{equation}
For even $p$ the coefficient $b_p$ is always zero, since $B_3,B_5,\ldots$ all vanish. In the endpoint model the leading pole thus appears only at even orders in $G$.
At $G^4$ the pole is $E_{\rm cm}(F^\prime(\gamma)-2)E_{\rm rad}^{(3)}/(6\epsilon)$ in the coefficient $N^{(4)}$, in agreement with Ref.~\cite[Eq.~(72)]{gms}. At $G^5$ the endpoint contribution to the double pole vanishes. At $G^6$ the model gives $1/180$ for the triple-pole coefficient in Eq.~\eqref{eq:gravpole}. Whether this accounts for the full leading pole requires a higher-order analysis of soft regions and the other operator insertions.

The two zeros have different origins. At $G^3$ the sum in Eq.~\eqref{eq:gravzero} takes a whole column and vanishes by the column rule. At $G^5$ the endpoint model takes only the edge of a row of $W$. It vanishes because $B_3=0$.

In our endpoint model the phases commute, so we could add up the targets. For noncommuting $X$ and $Y$, take the source $XEAY$ in Fig.~\ref{fig:twox}. Writing the matrices in the order in which they appear in each target, we get $XY/12-YX/12=[X,Y]/12$. For phases we need only the sum. For color we need every word.

\section{Discussion}\label{sec:discussion}
Webs follow the Magnusian as far as the time order goes. In a connected web, whenever the source has one, the mixing matrix is a table of Magnus weights up to a sign, with the arrows in the source and the colors in the target. When the arrows close into a cycle no time order is left, and yet the general Magnus formula still gives the row. We asked what the Magnus weights of all time orders and colorings have in common. They all live in one space of rows, and marking a single piece gives this space a basis. The mark sees only the diagrams in which every piece leads to it, and yet their rows span the whole space. An entry of a marked matrix is a signed replica count, and for a source with a time order it is also a causal response. The first shows that it is an integer, and the second when it vanishes.

The columns share a zero. Averaged over the time orders, the Magnus weights of a column cancel, and this is the rule that Gardi, Smillie and White conjectured. The sort is all we need for it. The colors and the integrals never enter.

How much of a web survives its color is a question for each gauge group, and the marked rows give it a place to start. On a fundamental line of $\SU(3)$ the four-loop web keeps six of its 24 directions. The cycle of fundamental exchanges keeps all of its own. The columns raise a question of their own. Weighted by $s$, the whole column adds up to zero, but a pole of the kinematic integrals may know only a part of it. In gravity this part is a Bernoulli number, as long as the pole comes from the two ends of the evolution (Sec.~\ref{sub:gravity}). For webs it would be interesting to see which part.

\acknowledgments

We used AI models (Claude Opus and ChatGPT Astra) to search the literature, manipulate equations, and generate figures, and to assist with editing and the presentation of proofs. We verified every output independently, and we take full responsibility for the final results.

\appendix

\section{The Dynkin basis and connected blocks}\label{app:dynkin}

\paragraph{The Dynkin basis.}
For a connected graphic arrangement the acyclic construction is an instance of the Dynkin projection on chambers of Aguiar and Mahajan \cite[Chaps.~10--14]{topics}. We give the dictionary to fix the side of the action and the sign. We take real coordinates modulo translation, with an arrow $i\to j$ for $z_i<z_j$. A weak ordering of the coordinates gives a face, which retains only comparisons across edges. Its Tits action on a chamber replaces the strict comparisons and preserves the old ones at ties. This is our stable sort, written on row vectors.

For at least two vertices we choose the half-space
\begin{equation}
 h_v=\left\{z:\sum_{i\ne v}(z_i-z_v)\ge0\right\}.
\end{equation}
Its boundary contains no positive-dimensional flat, since any such flat allows a block not containing $v$ to move independently. Thus $h_v$ is generic. Consider a face with $b$ equality blocks (connected by tied edges). It lies in $h_v$ precisely when the block of $v$ is the unique minimum of its quotient poset. In this case all coordinates are at least $z_v$. Otherwise we can move another minimal block arbitrarily far below $z_v$.

We now group the ordered partitions in Eq.~\eqref{eq:m2} by the face they induce. They are strict surjections on the quotient poset with the marked block on level one. The first level may be any subset $S$ of the minimal blocks containing that block. Strict order reciprocity at $-1$ assigns $(-1)^{b-|S|}$ to the signed sum on the remainder. Summing over $S$, we get zero unless the minimum is unique, and then $(-1)^{b-1}$. This is precisely the face coefficient of $\theta_{h_v}$~\cite[Eq.~(14.1)]{topics}. The faces have rank $b-1$ in the translation quotient.

Consequently the chambers whose opposites lie in $h_v$ are indexed by the orientations with unique sink $v$. Their projected images give the Dynkin basis~\cite[Prop.~14.16]{topics}. The same rows are the right-normed brackets in the free partially commutative Lie algebra of the graph~\cite[Thm.~2]{akv}. For the Lie space and the flat summands of the chamber module see~\cite[Lemma~13.26]{topics}. The integer face sum and the pivot property are already visible in this theory. We use the comparison-subset formula \eqref{eq:m3} directly on line orders, including those containing cycles.

\paragraph{Connected blocks.}
There is another way to compute a marked entry, and it needs no spider coefficient. We fix the target $Q$, which may have directed cycles. We partition its vertices into weakly connected induced blocks, discard all internal comparisons in the quotient and require $Q/\pi$ to be acyclic. Let $\mathcal P^-_v(Q)$ be the partitions with $[v]_\pi$ the unique source, and $\mathcal P^+_v(Q)$ those with $[v]_\pi$ the unique sink. With $f_B(x)=F_x(P|_B,Q|_B)$ and $k=|\pi|$, we have
\begin{equation}
\begin{aligned}
 (F_xD_v)(P,Q)
 &=\sum_{\pi\in\mathcal P^-_v(Q)}
   (-1)^{k-1}\prod_{B\in\pi} f_B(x)\\
 &=\sum_{\pi\in\mathcal P^+_v(Q)}
   (-1)^k\prod_{B\in\pi} f_B(-x).
\end{aligned}
\end{equation}

For the first line we group the ordered partitions of the outer operation by the connected components within each level. Distinct adjacent components require strictly ordered levels. The sorts on the components of one level are independent, so each component contributes $f_B(x)$ by \eqref{eq:unmarkedbridge}. The signed sum with $[v]_\pi$ in the first level gives $(-1)^{k-1}$ for a unique source and zero otherwise, by the strict partition cancellation above. For the second line we use $\mathsf P_{-x}\diamond\dd \mathsf P_x=-(\dd \mathsf P_{-x})\diamond \mathsf P_x$ and expand $\mathsf P_x$ as the inverse of $\mathsf P_{-x}$. The marked level now lies last in the target order, so the same cancellation, with arrows reversed, selects a unique sink. The leading minus sign changes $(-1)^{k-1}$ to $(-1)^k$.

\begin{figure}[!ht]
\centering
\begin{tikzpicture}[web19]
\foreach \k in {0,1}{
 \begin{scope}[shift={(218*\k,0)}]
    \coordinate (a) at (-32,2);
    \coordinate (b) at (4,21);
    \coordinate (c) at (4,-18);
    \coordinate (d) at (43,-18);
    \ifnum\k=0
      \draw[line width=.66pt,dash pattern=on 2.4pt off 2.1pt,webgray,
          rounded corners=10pt] (-8,-36) rectangle (17,39);
    \else
      \draw[line width=.66pt,dash pattern=on 2.4pt off 2.1pt,webgray,
          rounded corners=10pt] (-47,12)--(1,40)--(18,40)--(18,-36)--(1,-36)--(-47,-8)--cycle;
    \fi
    \foreach \u/\w in {a/b,b/c,c/a,c/d}
      \draw[wmCmp] (\u)--(\w);
    \node[wmRoot] at (a) {} node[above=3.9pt,webred] at (a) {$1$};
    \node[wmDot] at (b) {} node[above=3pt] at (b) {$2$};
    \node[wmDot] at (c) {} node[below=3pt] at (c) {$3$};
    \node[wmDot] at (d) {} node[below=3pt] at (d) {$4$};
    \node[font=\large] at (62,0) {$\longmapsto$};
    \ifnum\k=0
      \draw[wmCmp] (85,0) to[bend left=44] (119,0);
      \draw[wmCmp] (119,0) to[bend left=44] (85,0);
      \draw[wmCmp] (119,0)--(151,0);
      \node[wmRoot] at (85,0) {} node[below=5pt,webred] at (85,0) {$1$};
      \node[wmDot] at (119,0) {} node[below=5pt] at (119,0) {$23$};
      \node[wmDot] at (151,0) {} node[below=3pt] at (151,0) {$4$};
    \else
      \draw[wmCmp] (101,0)--(147,0);
      \node[wmRoot] at (101,0) {} node[below=4pt,webred] at (101,0) {$123$};
      \node[wmDot] at (147,0) {} node[below=3pt] at (147,0) {$4$};
    \fi
    \node[wmBase] at (55,-58) {\ifnum\k=0 $\pi=1\,|\,23\,|\,4$\else
                      $\pi=123\,|\,4$\fi};
 \end{scope}}
\end{tikzpicture}
\caption{\label{fig:blocks}A cycle remains if we merge $2$ and $3$. It disappears if we include $1$ as well.}
\end{figure}
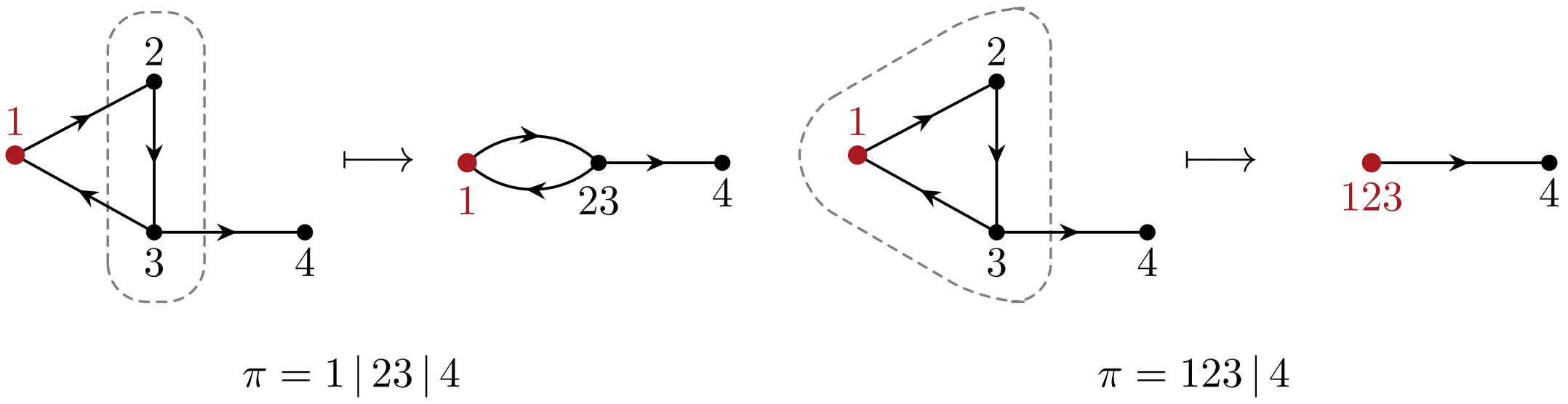

No contributing partition can split a strongly connected component of $Q$, since a directed closed walk through two of its blocks would remain in the quotient (Fig.~\ref{fig:blocks}). For a fixed target the marked entry is thus constant as the mark moves inside one such component. Moreover, if $P$ and $Q$ disagree on an internal comparison of this component, the entry is zero for every mark. All its replica levels must tie in the block containing it, and ties preserve the source. In particular, for a strongly connected $Q$ the entire column is $(F_xD_v)(P,Q)=x\,\delta_{PQ}$ for every $v$.

\section{The marked row}\label{app:row}

Suppose that the gluons other than $b$ have no directed cycle among themselves. We can then put them in a single order that agrees with $P$ on every line. In the sum for $D_b(P,:)$ in Eq.~\eqref{eq:m2}, let $S$ be the set of gluons that share the first block with $b$. They keep their order. The others are divided over later blocks with one minus sign per block.
Within each later block we use the single order just chosen. We fix the resulting word before restricting it to the lines.
A new block must start wherever this word goes against the original order and may start at any other place. The optional starts cancel in pairs, and only the completely reversed word remains, with one sign per gluon. Restricting the words to the lines, we find
\begin{equation}
 D_b(P,:)=\sum_{S\not\ni b}(-1)^{|S^c|}\,P|_{\{b\}\cup S}\ \mathrm{rev}\big(P|_{S^c}\big) .
\end{equation}
Here $S^c$ contains the gluons that are neither $b$ nor in $S$, and $\mathrm{rev}$ reverses the order of these gluons on every line and keeps the internal order of each. We place the second diagram behind the first.

We now consider an arrow from $u$ to $v$ with $u\ne b$. If $u$ stays in $S$, it still comes before $v$, whether or not $v$ stays. If $u$ moves, it comes after $v$ in both cases. The arrow is thus reversed precisely when $u$ moves, and this gives Eq.~\eqref{eq:row}. If some gluon other than $b$ has no arrow to reverse, its two terms cancel and the row vanishes.

For a returning gluon $b=B$ the exchanges between its ends stay between them or move behind the second end. Those before the first end stay there or move behind both. Every exchange that moves gives a minus sign, and the ones that move appear in reverse order. This gives the commutators of Eq.~\eqref{eq:words}.

\section{Independence of the six colors}\label{app:local}

We work over the complex numbers. In fundamental normalization,
\begin{equation}
 \sum_a T_a X T^a=\tr(X)\1-X/N,\qquad
 Q(w)=\sum_{S\subseteq [d]}(-1)^{d-|S|}\tr(X_{w|_S})X_{\mathrm{rev}(w|_{S^c})}.
\end{equation}
Here $S$ selects positions in the word, the trace of the empty product is $N$, and $d\ge1$. The scalar part of completeness cancels because the innermost bracket kills the identity. Each input can be shifted by the identity, so we can take any matrices.

We close $Q(w)$ with one more matrix $X_0$ and take the trace. Each term is then a product of traces, one for each cycle of a permutation of $0,1,\ldots,d$. The empty $S$ gives the single cycle $(0,\mathrm{rev}(w))$ with coefficient $(-1)^dN$, and every other $S$ gives two cycles. No two words share their single cycle, so the colors are independent as soon as the permutations are.

These permutations are independent provided each cycle type $(l_1,\ldots,l_c)$ satisfies $\sum_i\lceil l_i/2\rceil\le N$. To see this, we take a nonzero coefficient of maximal cycle count in a putative relation. Within each cycle we pair consecutive positions, leaving a singleton if needed. We give each pair or singleton its own basis vector in an input tensor. The same output as the chosen permutation can only be obtained by right multiplying by swaps in these pairs. Each swap splits off a fixed point, increasing the cycle count. Hence the chosen coefficient must vanish.

For one or two cycles the sum is at most $\lfloor(d+3)/2\rfloor$. This is at most $N$ for $d\le2N-2$. The $d!$ colors $Q(w)$ are therefore independent throughout this range, which includes $d=3$ and $N=3$.

\bibliography{references}

\providecommand{\href}[2]{#2}\begingroup\raggedright\begin{thebibliography}{10}

\bibitem{diagrammar}
L.~Guo, J.-H. Kim, J.-W. Kim, S.~Kim, S.~Lee, and J.-R. Li, ``{The Diagrammar
  of Quantum Magnusian},''
  \href{http://dx.doi.org/10.1007/JHEP11(2026)101}{{\em JHEP} {\bfseries 11}
  (2026) 101}, \href{http://arxiv.org/abs/2605.25473}{{\ttfamily
  arXiv:2605.25473}}.

\bibitem{hopf}
L.~Guo, J.-H. Kim, J.-W. Kim, S.~Kim, S.~Lee, and J.-R. Li, ``{A Hopf Algebraic
  Theory of the Quantum Magnusian},''
  \href{http://arxiv.org/abs/2609.33587}{{\ttfamily arXiv:2609.33587}}.

\bibitem{causal}
L.~Guo and S.~Kim, ``{Magnus weights from observable causality}.'' Companion
  manuscript, 2026.

\bibitem{gardi}
E.~Gardi and C.~D. White, ``{General properties of multiparton webs: proofs
  from combinatorics},'' \href{http://dx.doi.org/10.1007/JHEP03(2011)079}{{\em
  JHEP} {\bfseries 03} (2011) 079},
  \href{http://arxiv.org/abs/1102.0756}{{\ttfamily arXiv:1102.0756}}.

\bibitem{connected}
E.~Gardi, J.~M. Smillie, and C.~D. White, ``{The non-Abelian exponentiation
  theorem for multiple Wilson lines},''
  \href{http://dx.doi.org/10.1007/JHEP06(2013)088}{{\em JHEP} {\bfseries 06}
  (2013) 088}, \href{http://arxiv.org/abs/1304.7040}{{\ttfamily
  arXiv:1304.7040}}.

\bibitem{brand}
A.~Brandhuber, G.~R. Brown, S.~MacDonald, P.~Pichini, G.~Travaglini, and
  P.~{Vives Matasan}, ``{The classical limit of the Magnus expansion},''
  \href{http://arxiv.org/abs/2609.40291}{{\ttfamily arXiv:2609.40291}}.

\bibitem{replica}
E.~Gardi, E.~Laenen, G.~Stavenga, and C.~D. White, ``{Webs in multiparton
  scattering using the replica trick},''
  \href{http://dx.doi.org/10.1007/JHEP11(2010)155}{{\em JHEP} {\bfseries 11}
  (2010) 155}, \href{http://arxiv.org/abs/1008.0098}{{\ttfamily
  arXiv:1008.0098}}.

\bibitem{topics}
M.~Aguiar and S.~Mahajan, {\em {Topics in Hyperplane Arrangements}}, vol.~226
  of {\em Mathematical Surveys and Monographs}.
\newblock American Mathematical Society, Providence, RI, 2017.
\newblock Numbers refer to the version on the first author's web page.

\bibitem{renorm}
E.~Gardi, J.~M. Smillie, and C.~D. White, ``{On the renormalization of
  multiparton webs},'' \href{http://dx.doi.org/10.1007/JHEP09(2011)114}{{\em
  JHEP} {\bfseries 09} (2011) 114},
  \href{http://arxiv.org/abs/1108.1357}{{\ttfamily arXiv:1108.1357}}.

\bibitem{webpos}
M.~Dukes, E.~Gardi, H.~McAslan, D.~J. Scott, and C.~D. White, ``{Webs and
  Posets},'' \href{http://dx.doi.org/10.1007/JHEP01(2014)024}{{\em JHEP}
  {\bfseries 01} (2014) 024}, \href{http://arxiv.org/abs/1310.3127}{{\ttfamily
  arXiv:1310.3127}}.

\bibitem{walks}
C.~A. Athanasiadis and P.~Diaconis, ``{Functions of random walks on hyperplane
  arrangements},'' {\em Adv. Appl. Math.} {\bfseries 45} (2010) 410--437,
  \href{http://arxiv.org/abs/0912.1686}{{\ttfamily arXiv:0912.1686}}.

\bibitem{eikonal}
J.-H. Kim, J.-W. Kim, S.~Kim, and S.~Lee, ``Classical eikonal from {M}agnus
  expansion,'' \href{http://dx.doi.org/10.1007/JHEP01(2025)111}{{\em JHEP}
  {\bfseries 01} (2025) 111}, \href{http://arxiv.org/abs/2410.22988}{{\ttfamily
  arXiv:2410.22988}}.

\bibitem{gms}
R.~Gonzo, G.~Mogull, and B.~Sauer, ``Soft factorisation of {WQFT} and the
  spinning {4PM} {M}agnusian,''
  \href{http://arxiv.org/abs/2611.25090}{{\ttfamily arXiv:2611.25090}}.

\bibitem{mss}
A.~Mitov, G.~Sterman, and I.~Sung, ``{Diagrammatic exponentiation for products
  of Wilson lines},'' \href{http://dx.doi.org/10.1103/PhysRevD.82.096010}{{\em
  Phys. Rev. D} {\bfseries 82} (2010) 096010},
  \href{http://arxiv.org/abs/1008.0099}{{\ttfamily arXiv:1008.0099}}.

\bibitem{white}
C.~D. White, ``{New web mixing matrices from posets},''
  \href{http://arxiv.org/abs/2612.15126}{{\ttfamily arXiv:2612.15126}}.

\bibitem{dukes}
M.~Dukes, E.~Gardi, E.~Steingr\'imsson, and C.~D. White, ``{Web worlds,
  web-colouring matrices, and web-mixing matrices},'' {\em J. Combin. Theory
  Ser. A} {\bfseries 120} (2013) 1012--1037,
  \href{http://arxiv.org/abs/1301.6576}{{\ttfamily arXiv:1301.6576}}.

\bibitem{dw}
M.~Dukes and C.~D. White, ``{Web matrices: structural properties and generating
  combinatorial identities},'' {\em Electron. J. Combin.} {\bfseries 23} (2016)
  P1.45, \href{http://arxiv.org/abs/1603.01589}{{\ttfamily arXiv:1603.01589}}.

\bibitem{mac}
S.~MacDonald, ``{Geometry of classical Magnus amplitudes},''
  \href{http://arxiv.org/abs/2612.17555}{{\ttfamily arXiv:2612.17555}}.

\bibitem{boom}
E.~Gardi, M.~Harley, R.~Lodin, M.~Palusa, J.~M. Smillie, C.~D. White, and
  S.~Yeomans, ``{Boomerang webs up to three-loop order},''
  \href{http://dx.doi.org/10.1007/JHEP12(2021)018}{{\em JHEP} {\bfseries 12}
  (2021) 018}, \href{http://arxiv.org/abs/2110.01685}{{\ttfamily
  arXiv:2110.01685}}.

\bibitem{ordered}
R.~P. Stanley, {\em {Ordered structures and partitions}}, vol.~119 of {\em Mem.
  Amer. Math. Soc.}
\newblock Amer. Math. Soc., 1972.

\bibitem{bd}
D.~Bayer and P.~Diaconis, ``{Trailing the dovetail shuffle to its lair},'' {\em
  Ann. Appl. Probab.} {\bfseries 2} (1992) 294--313.

\bibitem{mielnik}
B.~Mielnik and J.~Pleba\'nski, ``{Combinatorial approach to
  Baker--Campbell--Hausdorff exponents},'' {\em Ann. Inst. H. Poincar\'e A}
  {\bfseries 12} (1970) 215--254.

\bibitem{strichartz}
R.~S. Strichartz, ``{The Campbell--Baker--Hausdorff--Dynkin formula and
  solutions of differential equations},'' {\em J. Funct. Anal.} {\bfseries 72}
  (1987) 320--345.

\bibitem{cweb}
N.~Agarwal, A.~Danish, L.~Magnea, S.~Pal, and A.~Tripathi, ``{Multiparton webs
  beyond three loops},'' \href{http://dx.doi.org/10.1007/JHEP05(2020)128}{{\em
  JHEP} {\bfseries 05} (2020) 128},
  \href{http://arxiv.org/abs/2003.09714}{{\ttfamily arXiv:2003.09714}}.

\bibitem{agar24}
N.~Agarwal, S.~Pal, A.~Srivastav, and A.~Tripathi, ``{Correlator webs of
  massive multiparton amplitudes at four loops: A study of boomerang webs},''
  \href{http://dx.doi.org/10.1103/PhysRevD.109.094038}{{\em Phys. Rev. D}
  {\bfseries 109} (2024) 094038},
  \href{http://arxiv.org/abs/2307.15924}{{\ttfamily arXiv:2307.15924}}.

\bibitem{five}
S.~Mishra, S.~Pal, A.~Srivastav, and A.~Tripathi, ``{Multiparton Cwebs at five
  loops},'' \href{http://dx.doi.org/10.1007/JHEP07(2024)078}{{\em JHEP}
  {\bfseries 07} (2024) 078}, \href{http://arxiv.org/abs/2305.17452}{{\ttfamily
  arXiv:2305.17452}}.

\bibitem{aguiar}
M.~Aguiar and S.~Mahajan, ``{Hopf monoids in the category of species},''
  \href{http://arxiv.org/abs/1210.3120}{{\ttfamily arXiv:1210.3120}}.

\bibitem{satprab}
A.~Satyanarayana and A.~Prabhakar, ``{New topological formula and rapid
  algorithm for reliability analysis of complex networks},''
  \href{http://dx.doi.org/10.1109/TR.1978.5220266}{{\em IEEE Trans. Reliab.}
  {\bfseries R-27} (1978) 82--100}.

\bibitem{sathag}
A.~Satyanarayana and J.~N. Hagstrom, ``{Combinatorial properties of directed
  graphs useful in computing network reliability},''
  \href{http://dx.doi.org/10.1002/net.3230110405}{{\em Networks} {\bfseries 11}
  (1981) 357--366}.

\bibitem{Damgaard}
P.~H. Damgaard, L.~Plant{\'e}, and P.~Vanhove, ``On an exponential
  representation of the gravitational {S}-matrix,''
  \href{http://dx.doi.org/10.1007/JHEP11(2021)213}{{\em JHEP} {\bfseries 11}
  (2021) 213}, \href{http://arxiv.org/abs/2107.12891}{{\ttfamily
  arXiv:2107.12891}}.

\bibitem{akv}
G.~Arunkumar, D.~Kus, and R.~Venkatesh, ``{Root multiplicities for Borcherds
  algebras and graph coloring},'' {\em J. Algebra} {\bfseries 499} (2018)
  538--569, \href{http://arxiv.org/abs/1612.01320}{{\ttfamily
  arXiv:1612.01320}}.

\end{thebibliography}\endgroup
\end{document}